\documentclass[aps,pra,reprint,amssymb,superscriptaddress]{revtex4-2}
\usepackage{amsmath,amssymb,amsfonts}
\usepackage{graphicx}
\usepackage{bm}
\usepackage{booktabs}
\usepackage[colorlinks=true,citecolor=blue,linkcolor=blue,urlcolor=blue]{hyperref}
\usepackage[capitalise,noabbrev]{cleveref}

\usepackage{float}
\makeatletter
\let\newfloat\newfloat@ltx
\makeatother
\usepackage{algorithm}
\usepackage{algpseudocode}
\usepackage[utf8]{inputenc}
\usepackage[T1]{fontenc}
\usepackage{orcidlink}
\usepackage{microtype}
\usepackage{enumitem}
\usepackage{adjustbox}
\usepackage[dvipsnames]{xcolor}
\usepackage{tikz}
\usepackage{wrapfig}
\usepackage{xurl}
\usepackage{array}[=2016-10-06]
\usepackage{siunitx}
\usetikzlibrary{arrows.meta,positioning,fit}
\newcommand{\ket}[1]{\left|#1\right\rangle}
\newcommand{\CCZ}{\ensuremath{\mathit{CCZ}}}
\DeclareMathOperator{\supp}{supp}
\DeclareMathOperator{\wt}{wt}
\DeclareMathOperator{\Vect}{Vect}
\DeclareMathOperator{\RREF}{RREF}
\DeclareMathOperator{\outcome}{outcome}
\definecolor{accent}{HTML}{1F4E79}
\definecolor{scenarioCode}{HTML}{D34B91}
\definecolor{scenarioHardware}{HTML}{169B87}
\definecolor{scenarioLayout}{HTML}{E79A35}
\definecolor{scenarioCircuits}{HTML}{7662C4}
\definecolor{scenarioAlgorithm}{HTML}{3A7BD5}
\setlist{nosep,leftmargin=*}
\renewcommand{\arraystretch}{1.08}

\begin{document}

\title{Hardware-Aware Scheduling and Resource Estimates \\ with qLDPC Codes on Neutral-Atom Arrays}

\author{Diane Zink}
\email{diane.zink@pasqal.com}
\affiliation{Pasqal}
\affiliation{Télécom Paris, Institut Polytechnique de Paris}
\author{Louis Vignoli}
\affiliation{Pasqal}

\begin{abstract}
Resource estimation provides key guidance for the design of efficient fault-tolerant quantum computers.
In particular, quantum attack on ECC-256 is a cryptographically-relevant widespread benchmark.
Quantum low-density parity-check (qLDPC) codes allow for spatially efficient computing architectures capable of such an application.
We investigate how to implement a qLDPC-based architecture through physical operations on a reconfigurable neutral-atom array.
To this end, we build a pipeline that compiles logical circuits into Pauli-product measurements and derives the atom configurations needed for syndrome extraction.
For a low-qubit ECC-256 algorithm ($1200$ logical qubits, $9\times10^7$ Toffoli gates) in a $[[510,16,24]]$ GB code architecture,
after some space-time tradeoffs made possible by an explicit breakdown,
we report an implementation cost of $180$ days and $101{,}900$ physical qubits that we compare against existing literature.
Atom movement dominates the runtime, with a syndrome-extraction round of $11.7$~ms.
Promising perspectives of neutral atom technology combined with recent progress in quantum error correction and quantum algorithms make these figures conservative estimates of future fault-tolerant quantum processors capabilities.
\end{abstract}

\maketitle

\section{Introduction}

Fault-tolerant quantum computation requires encoding logical qubits in error-correcting codes and implementing logical operations on them.
Together they lead to a large physical-resource overhead.
Resource estimates for cryptographically relevant algorithms have
progressed from surface codes~\citep{Gidney25,GidneyEkera21rsa} to qLDPC
codes.
High-rate qLDPC codes can reduce the physical-qubit cost of logical
storage~\citep{PanteleevKalachev2022,BreuckmannEberhardt2021}.
Recent
examples include the Pinnacle architecture~\citep{Iceberg26} and the neutral-atom architecture of Cain et al.~\citep{Oratomic26}.
Our focus is to connect logical-operation constructions to physical timing on neutral-atom hardware.
In the processor considered here, data qubits remain in fixed optical tweezers, while acousto-optic deflectors move ancillas to perform entangling gates and then to a separate region for measurement and reset.

We build a pipeline that compiles a logical circuit into Pauli-product measurements (PPMs)~\citep{Litinski19}, constructs their code-specific Tanner graphs, and edge-colors those graphs to obtain CNOT moments and successive atom configurations.
Rather than computing a complete deflector schedule, we use neutral-atom hardware assumptions~\citep{Zhou25,Viszlai26} to estimate transport times between configurations.
We then add gate, reset, measurement and classical-reaction times.
The physical layer is shared across codes, so a new CSS backend need only provide Tanner graphs for its logical PPMs.

We demonstrate the pipeline on the low-qubit elliptic-curve cryptography (ECC) algorithm with $1200$ logical qubits and $9\times10^7$ Toffoli operations of~\citep{Babbush26ECC} (see also~\citep{Schrottenloher2026Optimized}).
Following~\citep{Oratomic26}, we compile representative additions, controlled additions and lookups, then scale their costs to the full computation.
We perform Pauli-based computation~\citep{BravyiSmithSmolin2016,Litinski19} in a memory--processor--magic-factory architecture, as in~\citep{Oratomic26}.

Our main estimate uses a generalized-bicycle (GB) code.
We chose it for practical reasons rather than optimality, as its documented seed gadgets, bridges and parameters allow us to construct explicit Tanner graphs~\citep{Iceberg26,Webster25,Cross24qldpcSurgery}.
A Mitten-code backend illustrates the pipeline’s adaptability to a second CSS code.
Its results and limitations are presented in~\cref{app:mitten}~\citep{Bhardwaj26mitten}.
Other qLDPC families (lifted-product, bivariate-bicycle, etc.) could be studied by providing their PPM Tanner graphs, we leave this to future work.

Overall, our contributions are thus threefold.
First, we develop an estimation pipeline that takes the structure of the hardware into account.
The central difficulty is to go from a logical-level construction to the physical operations it requires.
Each Pauli-product measurement needs its own extended Tanner graph, whose interactions must be scheduled in parallel moments, and whose successive atom configurations must be reachable by moving atoms.
It replaces an assumed syndrome-extraction time with an operation-dependent estimate.
Second, we apply this pipeline to a space-efficient ECC-256 computation obtaining a traceable breakdown of runtime and physical-qubit requirements for a distance-24 generalized-bicycle implementation.
Third, the explicit timing breakdown identifies the architectural sources of runtime and enables a sensitivity analysis of how changes across the stack could improve scalability.

\section{Estimation framework}
\label{sec:estimation-framework}

\subsection{Pipeline and circuit units}

\begin{figure*}[t]
\centering
\includegraphics[width=\textwidth]{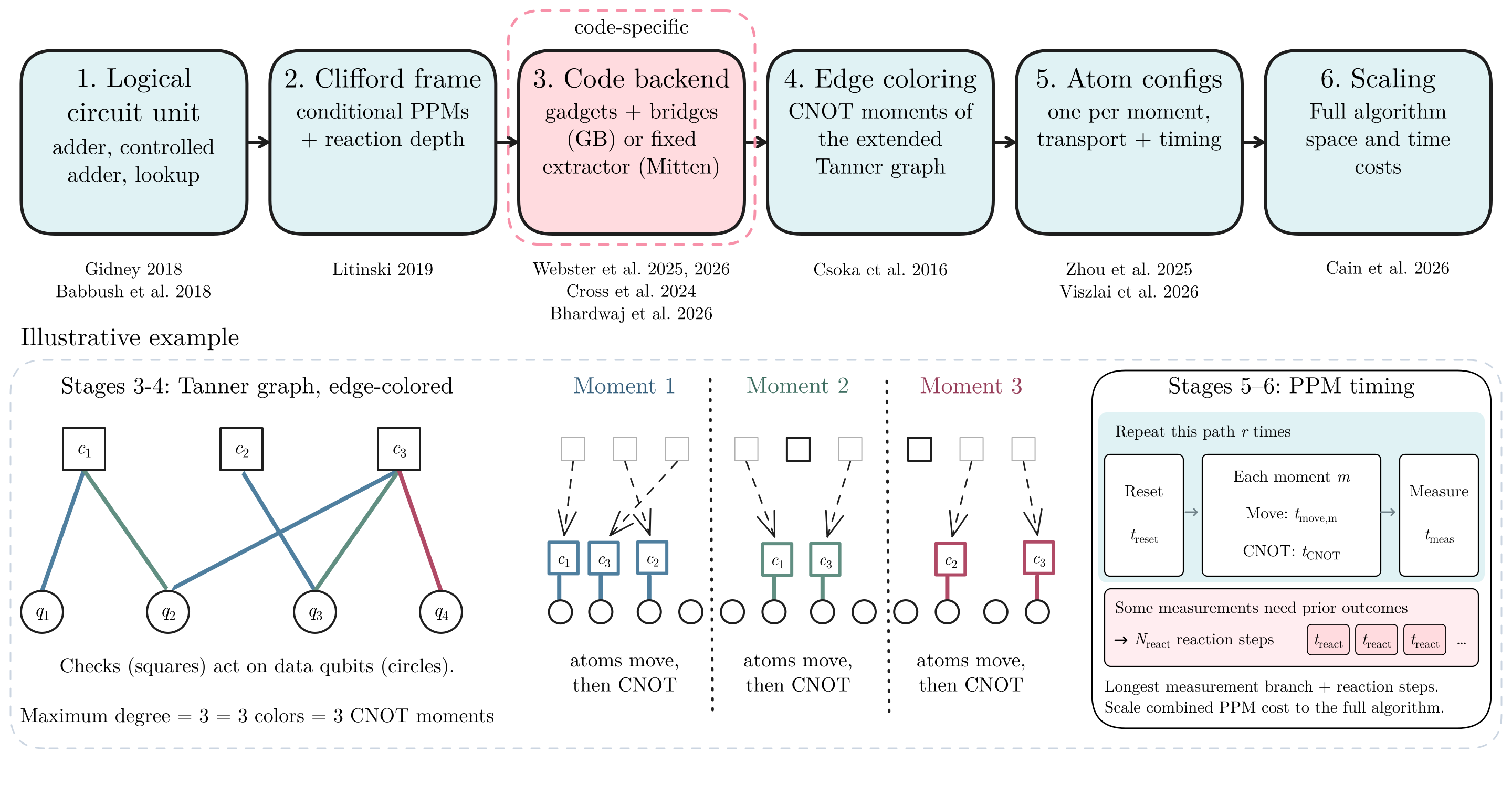}
\caption{Pipeline structure. A logical circuit unit is compiled into conditional Pauli-product measurements (2).
Each backend turns every Pauli-product measurement into an extended Tanner graph (3), whose edges are then grouped into sets that can be executed simultaneously, called CNOT moments (4). Each moment defines an atom configuration, and the transport between configurations gives the timing (5), which is scaled to the full computation (6).
The lower panels illustrate stages 3 to 6 on a small example: a Tanner graph with three checks (squares) and four data qubits (circles).
Its maximum degree is three, so its edges are colored with three colors, i.e.\ three CNOT moments.
In each moment, the ancilla atoms of the active checks move next to their data qubits and then apply the CNOTs.
The timing of one measurement is, for the $X$ and then the $Z$ checks, a reset, a move and a CNOT for each moment, and a measurement, repeated for each extraction round.
We add reaction steps when the measurement depends on earlier outcomes.}
\label{fig:pipeline}
\end{figure*}

The pipeline first transforms the logical circuit into a sequence of conditional PPMs following the Pauli-based computation framework of~\citep{BravyiSmithSmolin2016,Litinski19}.
Its code-specific stage, which we call the backend (\cref{fig:pipeline}), turns each PPM into a Tanner graph.
The following stages are common to all codes.
Clifford operations are tracked in a Clifford frame and measurements are rewritten through that frame~\citep{Litinski19}.
Pauli-product measurements must be sequenced so that those depending on the outcome of an earlier measurement are only performed after the corresponding classical reaction time has
passed~\citep{Zhou25}.
For the GB backend, we use extractor theory to construct gadgets for logical operations, and code automorphisms to map a small set of seed representatives to the logical operators~\citep{Webster25}.
This reduces the number of gadgets needed to reach all possible PPMs~\citep{Webster25}.
Each backend then converts the resulting PPMs into its architecture-specific Tanner graph~\citep{Webster25,Cross24qldpcSurgery}.
The extended Tanner graph holds the checks of the code blocks, the gadgets, and the bridges of one PPM.

Each CNOT between a check and a data qubit is an edge of the extended Tanner graph.
Two CNOTs can run in the same moment only if they share no qubit, so we assign
each edge to a moment such that all edges of a moment touch distinct checks and qubits.
This is an edge coloring, with one color per moment.
We use as few moments as possible in order to parallelize as much as possible.
A bipartite graph of maximum degree $\Delta$ can be colored with exactly $\Delta$ colors~\citep{csoka2016konigs}, so $\Delta$ moments are enough.
We color the $X$ and $Z$ checks separately, because X-check and Z-check ancillas are prepared differently, so their extractions are performed one after the other.

Each moment defines a configuration in which data qubits remain fixed and active check ancillas move next to them.
After a moment, an ancilla goes to the parking layer if a later moment reuses it, and to the measurement layer otherwise (\cref{fig:gb-3d-layout}).
We compute these configurations and the time between them~\citep{Zhou25,Viszlai26}.

All moves of one moment are parallel.
We do \emph{not} model precisely the individual atom trajectories and approximate the reconfiguration duration by taking the longest move, of length $\ell$, with a cubic-spline time $\sqrt{6\ell/a}$ at acceleration $a$~\citep{Zhou25}.
Hardware values used are summarized in \cref{tab:hw}.
One extraction round consists of an $X$ phase followed by a $Z$ phase, which reuse the same ancillas.
Each phase consists of the reset of the ancillas, its CNOT moments with the moves preceding each of them, and the measurement of the ancillas, so a round contains two resets and two measurements.
We write $M=M_X+M_Z$ for the total number of CNOT moments of the round.
Entangling gates are physically CZ gates on neutral-atom platforms.
The Hadamards turning them into CNOTs are absorbed into the neighboring Pauli-product measurements, so we write $\tau_{\mathrm{CNOT}}$ for the CZ gate time.
Reset and measurement are parallel over all ancillas and are not overlapped with transport.
The round duration is
\begin{equation}
t_{\mathrm{round}}=2\,\tau_{\mathrm{reset}}+\sum_{m=1}^{M}\Bigl(\tau_{\mathrm{CNOT}}+\sqrt{6
\,\ell_{\max}^{(m)}/a}\Bigr)+2\,\tau_{\mathrm{meas}},
\label{eq:round}
\end{equation}
where $\ell_{\max}^{(m)}$ is the longest 3D move in moment $m$, over all ancillas that enter the moment or leave it for the parking or measurement layer.
Parameters are listed in \cref{tab:hw}.
A PPM repeats an extraction round $r$ times, where $r = O(d)$ with $d$ the code distance.
When a step has several possible PPMs, we take the longest one, so the schedule is a worst case over branches.
Finally, we add $1~\mathrm{ms}$ for each step of the circuit in which an operation must wait for earlier measurement outcomes~\citep{Zhou25}.
This reaction time is not part of $t_{\mathrm{round}}$.
The full pipeline is illustrated in~\cref{fig:pipeline}.

The ECC-256 algorithm of~\citep{Babbush26ECC} is dominated by three arithmetic subroutines that act on $256$-bit numbers~\citep{Oratomic26}.
An \emph{adder} maps $\ket{a}\ket{b}\to\ket{a}\ket{a+b}$, with the addition taken modulo $2^{256}$, and a \emph{controlled adder} does the same conditionally on a control qubit.
A \emph{lookup} reads the entry of a classical table indexed by a $16$-qubit address register and XORs it into a $256$-qubit register called the \emph{word}.
Following~\citep{Oratomic26}, we assume that the $9\times10^7$ Toffoli gates of the algorithm split into $40\%$ adders, $50\%$ controlled adders and $10\%$ lookups.

The extrapolation from the compiled circuit units to the full computation uses self-contained units with a memory-processor-factory architecture similar to that used for the space-efficient architecture in~\citep{Oratomic26}.
For the GB backend, the memory parameters are the ones of the Pinnacle architecture~\citep{Iceberg26}.
At the beginning of every unit, all logical qubits bearing information are teleported from memory to the processor.
If needed, fresh $\ket{0}$ ancillas can be initialized directly in the processor.
At the end of the unit, all quantum outputs occupying processor slots are teleported back to memory.
We use ripple-carry adders and controlled adders built on the logical AND of~\citep{Gidney18}.
Each carry is computed with one logical AND and uncomputed by measurement.
Each AND is implemented by teleporting one $\ket{\CCZ}$ state.
The lookup circuit is from~\citep{Babbush18}.

\subsection{Code choices}

Our main estimate uses the $[[510,16,24]]$ generalized-bicycle (GB) code
of the Pinnacle architecture~\citep{Iceberg26}.
We choose it for practical reasons. Its documented parameters, seed gadgets and bridges allow us to construct explicit Tanner graphs for the required PPMs~\citep{Webster25,Cross24qldpcSurgery}.
The code parameters and logical error rate used in our estimate are summarized in \cref{tab:codes}.
The code encodes $16$ logical qubits per block, which limits the size of the circuit units that fit in the processor.

Better, more optimal codes exist in terms of encoding rate that would improve the quoted figures for moderate additional QEC complexity.
Our approach generalizes to them straightforwardly, see for example~\cref{app:mitten}.
To illustrate the adaptability of the pipeline, we additionally implement a
Mitten-code backend.
Its results and limitations are discussed in \cref{app:mitten}.

\begin{table}[t]
\centering
\scriptsize
\setlength{\tabcolsep}{3pt}
\renewcommand{\arraystretch}{1.18}
\begin{tabular}{@{}l
  p{0.4\columnwidth}@{}}
\toprule
& \textbf{GB} \\
\midrule
Code & $[[510,16,24]]$ \\
Max.\ code check weight & 6 \\
Max.\ extended code check weight & 26 \\
Logical error rate &
$4\times10^{-16}$~\citep{Iceberg26} \\
Gate method &
PPMs with gadgets and bridges~\citep{Webster25,Cross24qldpcSurgery,Iceberg26} \\
\bottomrule
\end{tabular}
\caption{Parameters of the generalized-bicycle (GB) code used for the ECC-256 estimate.
The code check weight is the largest number of qubits in a check of the code
itself.
The extended check weight is the largest one over all Pauli-product measurements, in the extended Tanner graph that adds the gadgets and bridges needed to measure a given logical operator.
Its high value comes from the unstructured gauge checks added in the gadgets and bridges (see \cref{sec:ppm-css}).
This could be mitigated by using other techniques of extractor theory \citep{maskara2026efficient}.
The logical error rate is per logical qubit and per logical cycle at physical
error rate $p=10^{-3}$.}
\label{tab:codes}
\end{table}

\subsection{Circuit-unit size}
\label{sec:circuit-units}

In the memory--processor--factory architecture, logical operations are performed in a processor block with $K_{\mathrm{GB}}=16$ logical slots.
Information is stored in memory blocks and teleported into the processor slots when needed.

For an ordinary adder batch of $n$ positions, the processor contains $2n$ data qubits and $n+1$ carry qubits~\citep{Gidney18}: the $n-1$ internal carries holding the outputs of the logical ANDs, the carry entering the batch, and the carry leaving it, which are read from and written to memory as in~\citep{Oratomic26},
\begin{equation}
N_{\mathrm{proc}}^{\mathrm{add}}(n)=3n+1.
\end{equation}
Thus the architectural maximum is $n=5$, which fills the $16$ slots.
For a controlled-adder batch, one global control qubit, and one additional temporary ancilla per position holding the AND of the control with the input bit, are required on top of the adder~\citep{Gidney18},
\begin{equation}
N_{\mathrm{proc}}^{\mathrm{cadd}}(n)=4n+2.
\end{equation}
The corresponding maximum is $n=3$, which uses $14$ slots.
The controlled-adder compute and uncompute are kept inside one circuit unit.
We compile the architectural maximum batches.

Following the space-efficient compilation of~\citet{Oratomic26}, we model lookup using unary iteration~\citep{Babbush18}.
The processor holds three address slots, which host the inputs and the output of one logical AND, and $K_{\mathrm{GB}}-3$ word qubits, splitting the $q_w=256$-qubit word into
\begin{equation}
n_{\mathrm{chunk}}
=\left\lceil\frac{q_w}{K_{\mathrm{GB}}-3}\right\rceil
\end{equation}
chunks.
Word qubits are initialized in $\ket{0}$ locally and teleported back to memory after each chunk.
Each chunk repeats the unary iteration over $2^{q_a}$ addresses ($q_a=16$), multiplying the lookup Toffoli count by $n_{\mathrm{chunk}}$.
The iteration contains two kinds of steps, in equal numbers that we call \emph{leaf} steps and \emph{upper} steps.
In a leaf step, the three slots already hold the qubits of the AND.
The step computes the AND, applies the CNOT fan-out onto the word qubits for two consecutive addresses, and uncomputes the AND by a measurement.
It doesn't need address transfer.
In an upper step, the AND acts on address qubits stored in memory.
Two of them are teleported into the slots and back out for the computation of the AND, and again for its uncomputation.
The fan-out is made of Clifford gates, absorbed in the Clifford frame, so the duration of a step does not depend on the word width.
We time both kinds of steps on circuits compiled by the pipeline, which gives $t_{\mathrm{leaf}}$ and $t_{\mathrm{upper}}$, and we time the teleportation of the slots and of the word qubits, $t_{\mathrm{tel}}$ for a two-qubit word chunk and $\delta t_{\mathrm{tel}}$ per additional word qubit.
One lookup then lasts
\begin{equation}
t_{\mathrm{lookup}}=n_{\mathrm{chunk}}\Bigl[2^{q_a-1}\bigl(t_{\mathrm{leaf}}+t_{\mathrm{upper}}\bigr)+t_{\mathrm{tel}}+\delta t_{\mathrm{tel}}\,(K_{\mathrm{GB}}-5)\Bigr].
\end{equation}

\subsection{Layout and hardware assumptions}

\begin{figure}[ht]
\centering
\includegraphics[width=0.9\linewidth]{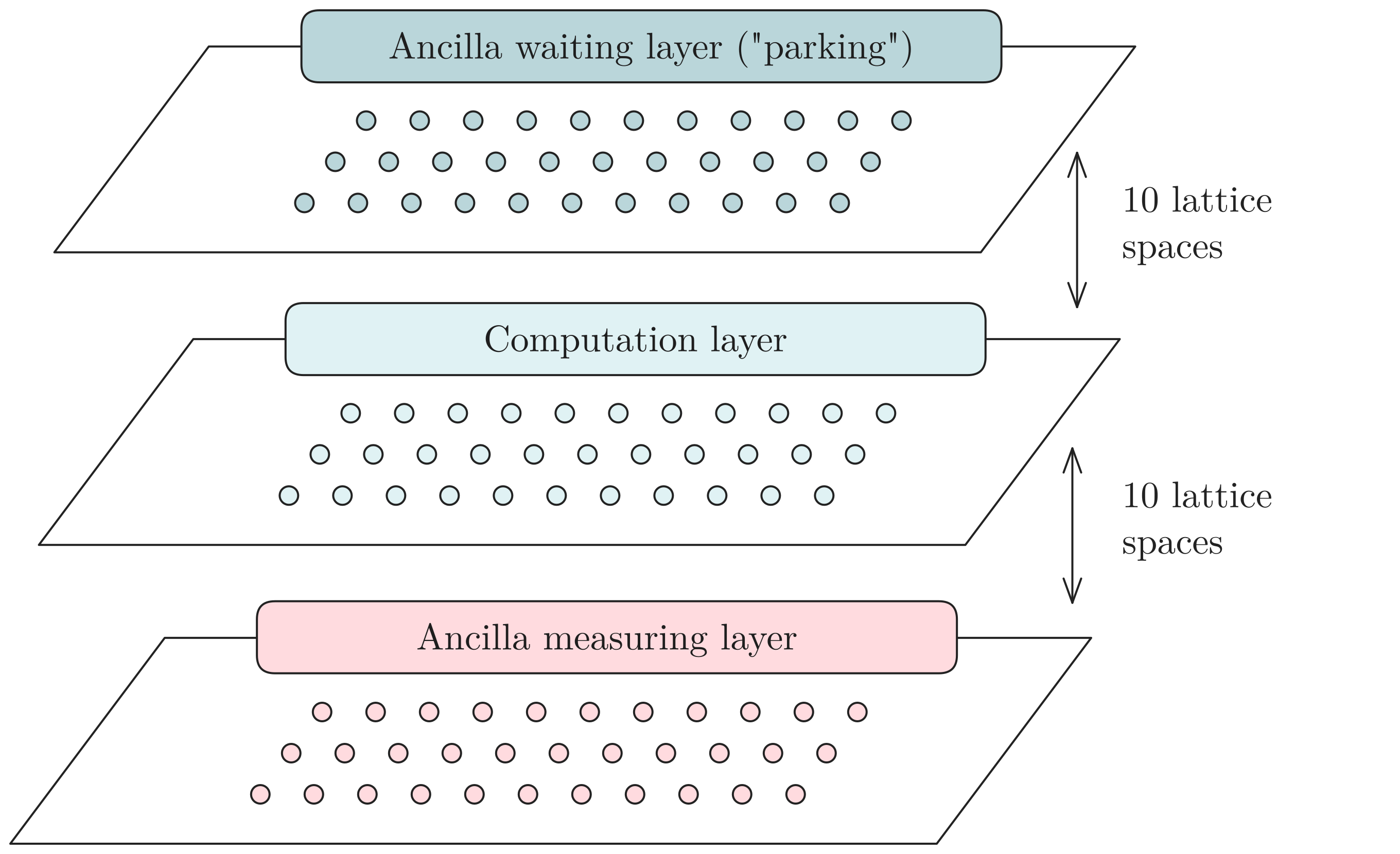}
\caption{Three-layer layout for processing, measurement, and parking.}
\label{fig:gb-3d-layout}
\end{figure}

We take the neutral-atom movement assumptions from~\citep{Zhou25} and the atom arrangement from~\citep{Viszlai26}.
We model the processor, measurement, and parking regions as three layers, with ancillas waiting in the parking layer between operations (\cref{fig:gb-3d-layout})~\cite{Pasqal2026}.
\begin{figure*}[ht]
\centering
\includegraphics[width=0.9\linewidth]{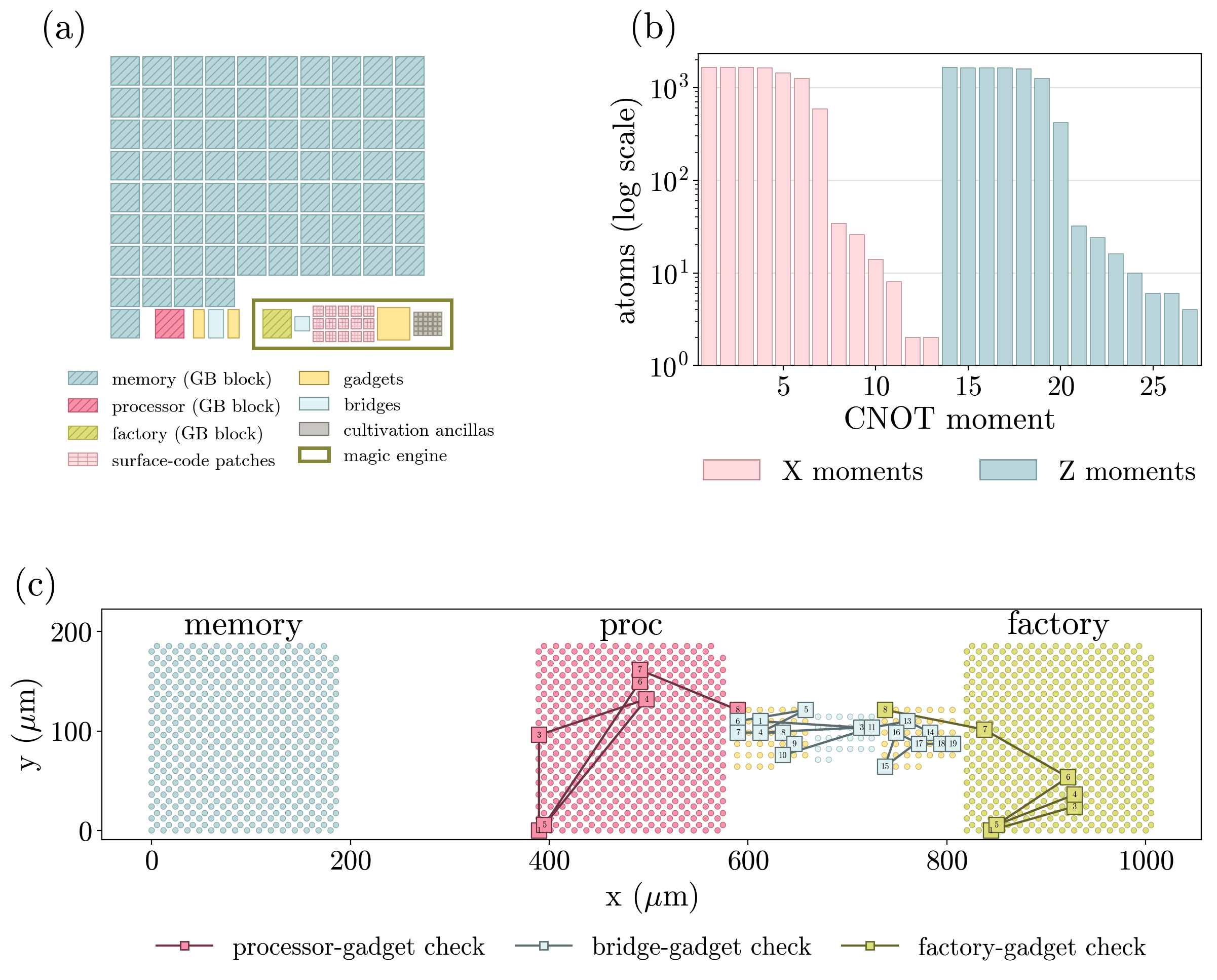}
\caption{Layout and an example measurement.
(a) Block view of everything on the QPU at peak, with the physical-qubit budget of \cref{eq:spacefoopint}.
Each square is one code block, with areas proportional to the number of physical qubits and one GB block ($765$ qubits) as the unit.
GB code blocks are hatched with stripes and surface-code patches are drawn with a grid.
(b) Number of atoms involved in each of the $27$ $X$ (pink) and $Z$ (blue) CNOT moments of one code cycle of the Pauli-product measurement shown in (c), on a log scale.
The final moments of each sector involve only a few atoms (as few as two),
yet their duration is similar to the ones involving all ancillas.
(c) Measurement of $Z_{q_5} Z_{\CCZ_2}$ spanning over two code blocks and their bridged extractors between a processor qubit and a magic-state ($\CCZ$) qubit, corresponding to an operation from a lookup circuit unit.
The paths of three check ancillas are displayed: a processor--gadget check, a  bridge--gadget check and a factory--gadget check, each drawn in the color of its block.
Each square carries the index of the step at which the ancilla reaches that position.
Step 1 is its initial position in the parking layer, and each following step is one CNOT moment in which the check is active, or one evacuation move at the end of its use.
The small dots are the atoms of the register, colored by block and by gadget or bridge role.
Blocks are separated by $12\times16=\qty{192}{\micro\metre}$ when no gadget or bridge is needed between them ($\qty{12}{\micro\metre}$ lattice spacing, $16$ atoms on one side of a block), with extra space added where gadgets are needed.
This does not increase runtime, because checks travel between blocks only when a gadget connects them.
For clarity, only one memory block is shown, though the full algorithm requires $75$ (\cref{eq:spacefoopint}).}
\label{fig:gb-generated-layout}
\end{figure*}

~\Cref{fig:gb-generated-layout} illustrates the block  placement used by the scheduler for a given PPM, as well as the path made by a given check on the register.
The memory, processor, and magic-engine blocks sit side by side.
The gadgets and the bridge that connect the blocks for this PPM are placed between them.
It also gives the number of checks implied in each $Z$-moment and $X$-moment.

With the parameters of \cref{tab:hw}, \cref{eq:round} gives a mean round duration $\bar t_{\mathrm{round}}=11.7$~ms.
Here $\bar t_{\mathrm{round}}$ is the total scheduled time divided by the number of extraction rounds, with each round weighted by its frequency and the longest PPM selected at each step.
This duration is compatible with reported neutral-atom coherence times reaching seconds under dynamical
decoupling~\citep{Bluvstein2022Transport,Manetsch2025Tweezer,Ma2022Universal,Barnes2022Register}.
\citet{Zhou25} assumes $10\,\mathrm{s}$.
However, the large number of rounds required by ECC amplifies their cost into a long total runtime.
Our explicit timing model makes it possible to identify which components of the round are most important to optimize (see~\cref{sec:disc-opportunities}).
Idle errors are not modeled here and remain for future work.

\begin{table}[t]
\scriptsize
\begin{tabular}{@{}lll@{}}
\toprule
Parameter & Value & Source\\
\midrule
CNOT time $\tau_{\mathrm{CNOT}}$ & $1~\mu$s & \citep{Zhou25}\\
Reset $\tau_{\mathrm{reset}}$, measurement $\tau_{\mathrm{meas}}$ & $0.5$~ms
each & \citep{Zhou25}\\
Reaction time $\tau_{\mathrm{reaction}}$ & $1$~ms per waiting step &
\citep{Zhou25}\\
Acceleration $a$ & $5500~\mathrm{m/s^2}$ & \citep{Zhou25}\\
Lattice spacing & $12~\mu$m & \citep{Zhou25}\\
Layer separation & $120~\mu$m & this work\\
Rounds per PPM $r$ & $26$ ($=d+2$) & \citep{Iceberg26}\\
\bottomrule
\end{tabular}
\caption{Hardware and timing parameters of the round model, \cref{eq:round}.}
\label{tab:hw}
\end{table}

\section{Results}
\label{sec:results}

We first give the total runtime and the code distance it requires, then the magic-state demand, the physical-qubit footprint, and the breakdown of the runtime.

\subsection{Runtime and code distance}

We assume a physical error rate $p=10^{-3}$, the value for which the logical error rates of~\citep{Iceberg26} and~\citep{Bhardwaj26mitten} are reported.
The GB logical-measurement error rates per logical qubit and cycle at $p=10^{-3}$ are $3\times10^{-11}$ at $d=16$ and $4\times10^{-16}$ at $d=24$~\citep{Iceberg26}, with $d_t^{\mathrm{GB}}=d+2$ extraction rounds per cycle.
The pipeline yields a total runtime $t_{\mathrm{full}}=1.64\times10^9$~s ($\simeq51.8$~years) for the full ECC-256 algorithm.
Counting the extraction rounds of the compiled schedule directly, and scaling the measured building blocks to the full computation, gives $1.40\times10^{11}$ rounds, i.e.\ approximately
\begin{equation}
C_{\mathrm{full}}=\frac{N_{\mathrm{rounds}}}{d_t^{\mathrm{GB}}}\simeq5.37\times10^9
\end{equation}
logical cycles, where $d_t^{\mathrm{GB}}=26$ rounds make up one logical cycle.
With $Q=1200$ logical qubits and
$C_{\mathrm{full}}\simeq5.37\times10^9$ logical cycles, the total is
\begin{equation}
N_{\mathrm{loc}}=Q C_{\mathrm{full}}\simeq6.44\times10^{12}.
\end{equation}
We apply the reported logical-measurement error rate per logical qubit per cycle to each of these exposures.
Under independent identical logical-location failures, and if no logical error is tolerated, the success probability is
\begin{equation}
P_{\mathrm{success}}=(1-p_L)^{N_{\mathrm{loc}}}.
\end{equation}
Distance $d=16$ gives $N_{\mathrm{loc}}p_L\simeq193$ expected logical failures, corresponding to a negligible success probability ($P_{\mathrm{success}}\simeq6\times10^{-84}$), and is therefore insufficient.
Distance $d=24$ gives $N_{\mathrm{loc}}p_L\simeq2.58\times10^{-3}$, so that
\begin{equation}
P_{\mathrm{success}}(d=24)\simeq99.74\%.
\end{equation}
The output error of the magic states is accounted for separately, in~\cref{par:magic}, where it is estimated to be negligible under the assumptions stated there.
We therefore use the distance-24 GB code for the baseline.
Its parameters are summarized in~\cref{tab:codes}.
Pinnacle 1.2~\citep{Pinnacle12} has since reported a lower simulated logical error rate for $d=16$ at $p=10^{-3}$ ($2\times10^{-13}$ per logical qubit and cycle), which would give about one expected failure for our $N_{\mathrm{loc}}$.
Such a smaller code, with its shorter cycle, is a promising improvement that we leave for future work.

\subsection{Magic-state demand}
\label{par:magic}

Each logical Toffoli consumes one $\ket{\CCZ}$ state.
We assume that these states are prepared outside the processor using an $8T$-to-$\CCZ$ protocol fed by the Pinnacle magic engine~\citep{Iceberg26}.

At $p=10^{-3}$, the engine cultivates and post-selects $\ket{T}$ states
with error $p_{\mathrm{in}}=10^{-4}$, using two $25$-qubit ancilla systems
per injected state and taking at most $8$ rounds~\citep{Iceberg26}.
It then distills $15$ such states into one with error $p_{\mathrm{out}}=10^{-9}$, using cultivated ancilla codes of distance $d_a=7$ and $r=2$ repetitions of the post-selection measurements.
The engine uses $4410$ physical qubits and rejects about $2\%$ of attempts, mainly during cultivation.
We take these parameters from \citep{Iceberg26} rather than simulating cultivation or distillation.

Of the algorithm's $9.0\times10^7$ Toffolis, $90\%$ are in adders and
$10\%$ in lookups.
The lookup circuit is repeated for each of the $n_{\mathrm{chunk}}=20$ chunks of the $256$-qubit word (\cref{sec:circuit-units}), giving a total demand of
\begin{equation}
N_{\CCZ}
=0.9\times9.0\times10^7
+20\times0.1\times9.0\times10^7
=2.61\times10^8
\end{equation}
$\ket{\CCZ}$ states.
Dividing by the total runtime gives the workload-averaged demand
\begin{equation}
R_{\CCZ}^{\mathrm{GB}}
=\frac{N_{\CCZ}}{t_{\mathrm{full}}}
=0.160~\mathrm{s}^{-1},
\end{equation}
or one $\ket{\CCZ}$ every $6.27$~s.
Each $\ket{\CCZ}$ requires eight $\ket{T}$ states, giving $N_T=8N_{\CCZ}=2.09\times10^9$ and
an average demand of
\begin{equation}
R_T^{\mathrm{GB}}
=\frac{N_T}{t_{\mathrm{full}}}
=8R_{\CCZ}^{\mathrm{GB}}
\simeq1.28~\mathrm{s}^{-1}.
\end{equation}
These workload averages do not capture demand variations between or
within subroutines.

Although a logical AND can use four $\ket{T}$ states~\citep{Gidney18}, we
assign one $\ket{\CCZ}$ per Toffoli-like operation, following
\citep{Oratomic26}.
This is not an optimized gate-level count, but it keeps the comparison direct.

To estimate the engine supply, we convert the reported cultivation and
distillation durations to seconds using the GB round duration
$\bar{t}_{\mathrm{round}}$.
The surface-code ancilla patches would generally have a different round duration, so this is a simplification.

In each engine cycle, the $15$ noisy $\ket{T}$ states are injected into the factory GB block in two batches, because at most ten logical measurements can run in parallel.
Each injection is a joint measurement between a logical sector of the GB block and a distance-$d_a$ ancilla code, repeated $d_a$ times.
Four post-selection measurements follow in series, each repeated $r$ times.
Post-selection depends on the injection outcomes so a reaction time $t_r$ is required after the start of the protocol and after the start of the second injection batch.
The engine-cycle duration in rounds is therefore
\begin{equation}
t_{\mathrm{me}}
=\max\{2d_a+4r,\;t_r+4r,\;d_a+t_r+3r\},
\end{equation}
where $t_r$ is expressed in rounds.
\citep{Iceberg26} takes $t_r=10$.
For $d_a=7$ and $r=2$, this gives $t_{\mathrm{me}}=23$ rounds, within one
GB logical cycle of $26$ rounds.
The $1$~ms reaction time in our hardware model would give $22$ rounds, so we retain $23$ as a slightly conservative value.

The engine cycle lasts $t_{\mathrm{eng}}=t_{\mathrm{me}}\bar{t}_{\mathrm{round}}\simeq0.27$~s.
With a reject rate $p_r\simeq2\%$, the mean accepted-state production rate is
\begin{equation}
R_T^{\mathrm{prod}}
=\frac{1-p_r}{t_{\mathrm{eng}}}
\simeq3.6~\mathrm{s}^{-1},
\end{equation}
about three times the workload-averaged demand of $1.28~\mathrm{s}^{-1}$.
This leaves some margin for a change in the assumed ancilla-round duration.

We do not simulate the $8T$-to-$\CCZ$ circuit.
Assuming it consumes one $\ket{T}$ state per layer and can be pipelined with production, its latency is about eight engine cycles ($\simeq2$~s), below the mean $6.27$~s interval between $\ket{\CCZ}$ states.
One engine could thus supply up to $R_T^{\mathrm{prod}}/8\simeq0.45~\mathrm{s}^{-1}$
$\ket{\CCZ}$ states.
Average demand ranges from about $0.13~\mathrm{s}^{-1}$ for adders to $0.18~\mathrm{s}^{-1}$ for lookups, below this estimated supply.
A detailed factory schedule would be needed to assess more precise fluctuations and possible stalls.

Finally, we estimate the output-state error.
We use $p_{\mathrm{out}}=10^{-9}$, as Pinnacle does for the Fermi--Hubbard model, rather than its $10^{-11}$ value for RSA-2048, because the resulting $\ket{\CCZ}$ error is much smaller.
The protocol consumes eight $\ket{T}$ states, one per layer. Following~\citep{Oratomic26}, each $T$ gate has marginal error approximately $2p_T$, where $p_T=p_{\mathrm{out}}$ is the
input-state error.
The output error is therefore $p_{\CCZ}\simeq28(2p_{\mathrm{out}})^2\simeq10^{-16}$, giving a total error of about $3\times10^{-8}$ over the $N_{\CCZ}$ states consumed.
The protocol's failure probability scales linearly with $p_T$~\citep{Oratomic26} so, at $p_T=10^{-9}$, we treat it as deterministic.

We neglect Clifford and idle errors in the $8T$-to-$\CCZ$ circuit.
As in~\citep{Oratomic26}, we assume $T$-gate errors dominate and that surgery errors are exponentially suppressed with the surgery-ancilla distance.
Even if all $16$ factory-block logical qubits were exposed to $p_L$ every cycle, their estimated contribution at $d=24$ would be
$16\times C_{\mathrm{full}}\,p_L\simeq3\times10^{-5}$, versus $2.6\times10^{-3}$ for the computation.
A more complete error analysis is left for future work.

\subsection{Physical-qubit footprint}

We estimate the peak footprint for the distance-24 GB implementation.
Each GB block stores $16$ logical qubits on $510$ data qubits.
Sequential $X$ and $Z$ checks extraction allows reusing the $255$ ancillas, giving $765$ physical qubits per block instead of $1020$.
Storing the $1200$ algorithmic logical qubits therefore requires $75$ blocks, or $57{,}375$ physical qubits.

The $4410$-qubit magic engine of~\citep{Iceberg26} includes a $1020$-qubit GB block.
Replacing it with our $765$-qubit block gives an engine footprint of $4155$ qubits.
It consists of one GB block, the factory block ($765$), ten measurement gadget
systems ($990$), fifteen surface-code ancilla patches of distance $d_a=7$
($15\times97=1455$), the bridges connecting them to the GB block
($15\times13=195$), and the cultivation ancillas ($15$ injected states
$\times$ $2$ systems $\times$ $25$ qubits $=750$).
The total footprint is therefore the memory ($75$ GB blocks), one processor
block ($765$), the engine with its factory block ($4155$), and a peak temporary gadget-and-bridge overhead ($975$):
\begin{equation}
\label{eq:spacefoopint}
N_{\mathrm{GB}}^{\mathrm{peak}}
=57{,}375+765+975+4155
=63{,}270 \ \text{qubits}.
\end{equation}
This footprint is illustrated in \cref{fig:gb-generated-layout}(a).
We assume the $8T$-to-$\CCZ$ circuit runs in-place  in the factory block’s unused sector, so we do not include additional space for it.
The engine's cultivation and distillation space is included in the $4155$ qubits above.
The controlled-adder control is already counted among the $1200$ algorithmic logical qubits.

\subsection{Space and time results}

\Cref{tab:ecc-results} summarizes the footprint and runtime estimates for the GB implementation.
We obtain a total runtime of $51.84$ years and a peak footprint of approximately $63{,}300$ physical qubits.
The runtime is obtained by scaling the pipeline timings of the compiled circuit units to the full ECC computation.

Lookups are the largest runtime contribution, accounting for
$32.5$ years, or approximately $63\%$ of the total. Adders and controlled adders contribute $9.4$ and $9.9$ years, respectively.
The lookup cost reflects the limited processor capacity. The
$256$-qubit word is divided into $20$ chunks, and the unary iteration is repeated for each chunk.

\begin{table}[t]
\centering
\scriptsize
\setlength{\tabcolsep}{4pt}
\renewcommand{\arraystretch}{1.18}
\begin{adjustbox}{max width=\columnwidth}
\begin{tabular}{lc}
\toprule
& \textbf{GB} \\
\midrule
Logical block & $k=16$, $d=24$ \\
Rounds/logical cycle & 26 \\
Adder compile batch & 5 \\
Controlled-adder batch & 3 \\
Lookup batch & 13 word qubits \\
Adder contribution & $9.4\,\mathrm{y}$ \\
Controlled adder & $9.9\,\mathrm{y}$ \\
Lookup & $32.5\,\mathrm{y}$ \\
Runtime & $\mathbf{51.84\,y}$ \\
Physical qubits & $\mathbf{\sim 63{,}300}$ \\
\bottomrule
\end{tabular}
\end{adjustbox}
 \caption{ECC-256 runtime and footprint estimates for the GB implementation.
The adder, controlled adder and lookup are the three subroutines of the algorithm.
Their batch sizes are the largest circuit units that fit in the $16$ logical slots of the processor.
Runtimes are summed over all executions of each subroutine in the full algorithm.}
\label{tab:ecc-results}
\end{table}

\begin{figure*}[ht]
\centering
\includegraphics[width=0.9\linewidth]{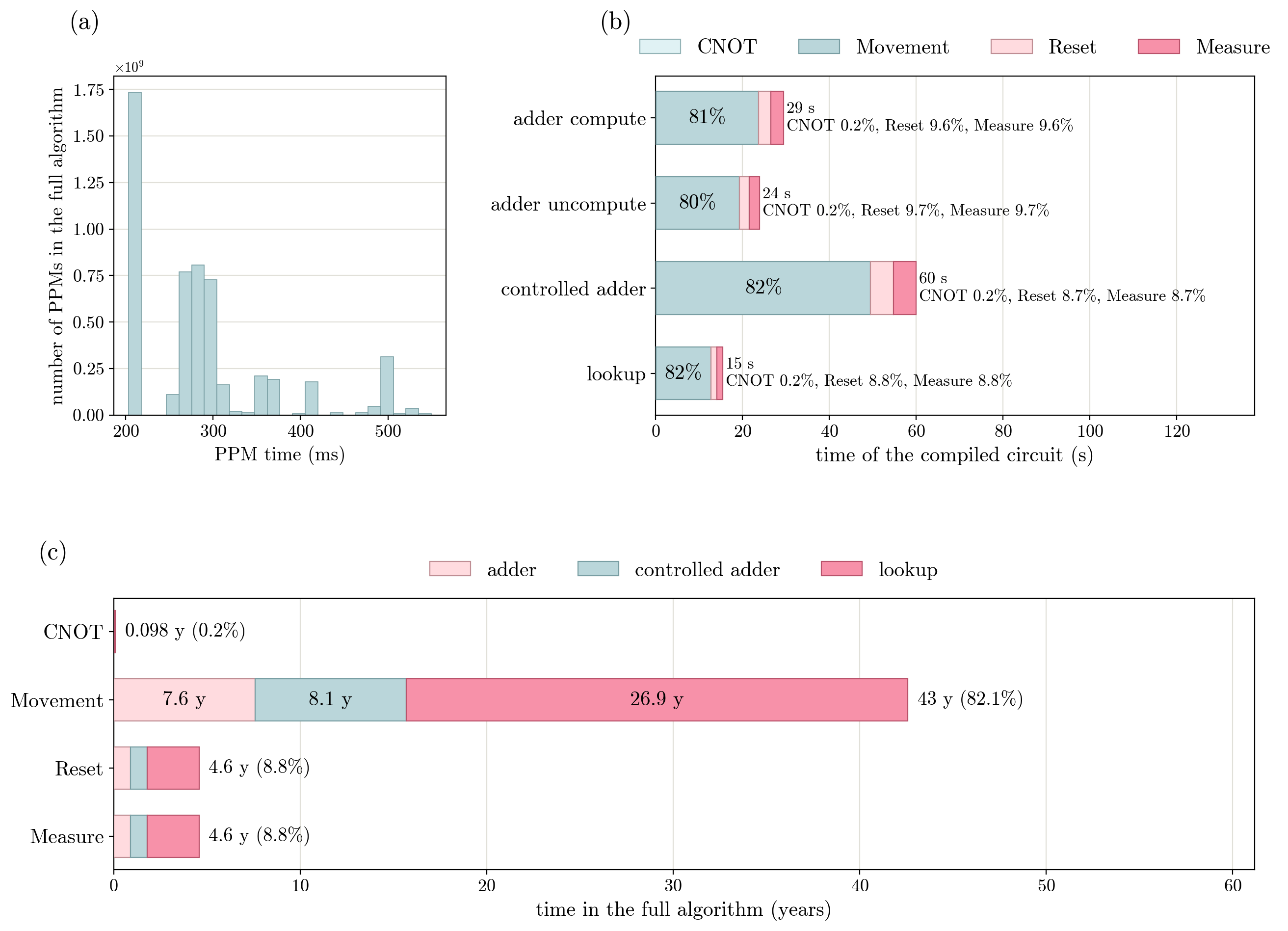}
\caption{Code and resource overview for the GB implementation of ECC-256, produced by the pipeline.
(a) Distribution of Pauli-product measurement durations in the full algorithm. Steps with several conditional branches are counted once, at the duration of their longest branch. Each step is weighted by the number of times it occurs in the full algorithm, i.e.\ the number of occurrences of its subroutine times the number of copies of the compiled unit in that subroutine, excluding reaction time that is counted separately.
(b) Time spent in each physical operations (CNOT, movement, reset, measurement) for each compiled subroutine (adder compute, adder uncompute, controlled adder, lookup), in seconds.
(c) Duration breakdown for the full ECC-256 algorithm ($51.8$ years).
Each bar is one primitive operations, split by the subroutine that spends the time (adder, controlled adder, lookup).
The time of each subroutine in the full algorithm is split between components according to the measured proportions of its compiled circuits.
Movement dominates in every piece and accounts for the majority of the runtime.
The physical-level breakdown makes this bottleneck explicit and provides a starting point for locating improvements.}
\label{fig:overviewgb}
\end{figure*}

\Cref{fig:overviewgb} gives a more detailed view of the pipeline output.
Panel (a) shows the durations of the Pauli-product measurements of the full algorithm, weighted by the number of times each occurs.
Panels (b) and (c) split the time by hardware component.
Atom movement takes about $82\%$ of the time, both in each compiled circuit and in the full algorithm.
Reset and measurement take about $8.8\%$ each, and the CNOT gates only $0.2\%$.
The two-qubit gate time therefore hardly matters for the runtime, whereas transport does greatly.
This breakdown identifies which parts of the physical execution to improve.

\section{Discussion}
\label{sec:discussion}

\subsection{Generality across codes and circuits}

Logical-level resource estimates typically assume the duration of a syndrome-extraction round, yet this duration sets the total runtime~\cite{Iceberg26,Oratomic26}.
Our pipeline replaces an assumed round duration with an estimate derived from atom configurations and hardware timing assumptions.
That way, it exposes where the time is spent, namely, under our assumptions, in the transport of atoms rather than in gates or measurements.
The exposed method is not specific to QEC code or the application---here GB and ECC.
Its inputs are a quantum circuit and the Tanner graphs of the measurements, so changing the algorithm or the code would not change the procedure.
We illustrate this with the $[[200,40,12]]$ Mitten code in \cref{app:mitten}.
The construction of Pauli-product-measurement gadgets is written for general CSS codes (\cref{sec:ppm-css}).
It could thus be applied to most of the codes currently studied in the literature.
However, it also means that the extractor's structure is not optimized for the code chosen.
This leaves space for improvement by picking better codes and well-adapted, cheaper gadget constructions~\cite{BerentCohenQuintavalle2026Lifted, maskara2026efficient}.
Nevertheless, this pipeline makes it possible to compare codes and architectures on the same hardware-level footing, something tedious to do for estimates at the logical level.

\subsection{Assumptions and limitations}
  \label{sec:disc-limits}

Several assumptions may make the present estimates optimistic.
We compute successive atom configurations, not a complete collision-free acousto-optic deflector schedule.
In particular, all moves of one moment are assumed to be parallel and to last as long as the longest one.
Atoms move individually along straight trajectories, without constraints from the deflectors or from collisions.
The ancilla schedule obtained by graph coloring is not constrained by error propagation mechanisms, possibly leading to suboptimal syndrome extraction circuits with weak logical performance guarantees.
Decoder throughput, atom loss, finite optical power, and magic-state factories are not scheduled end-to-end.
These are left for future work.

\begin{figure}[t]
\centering
\includegraphics[width=\columnwidth]{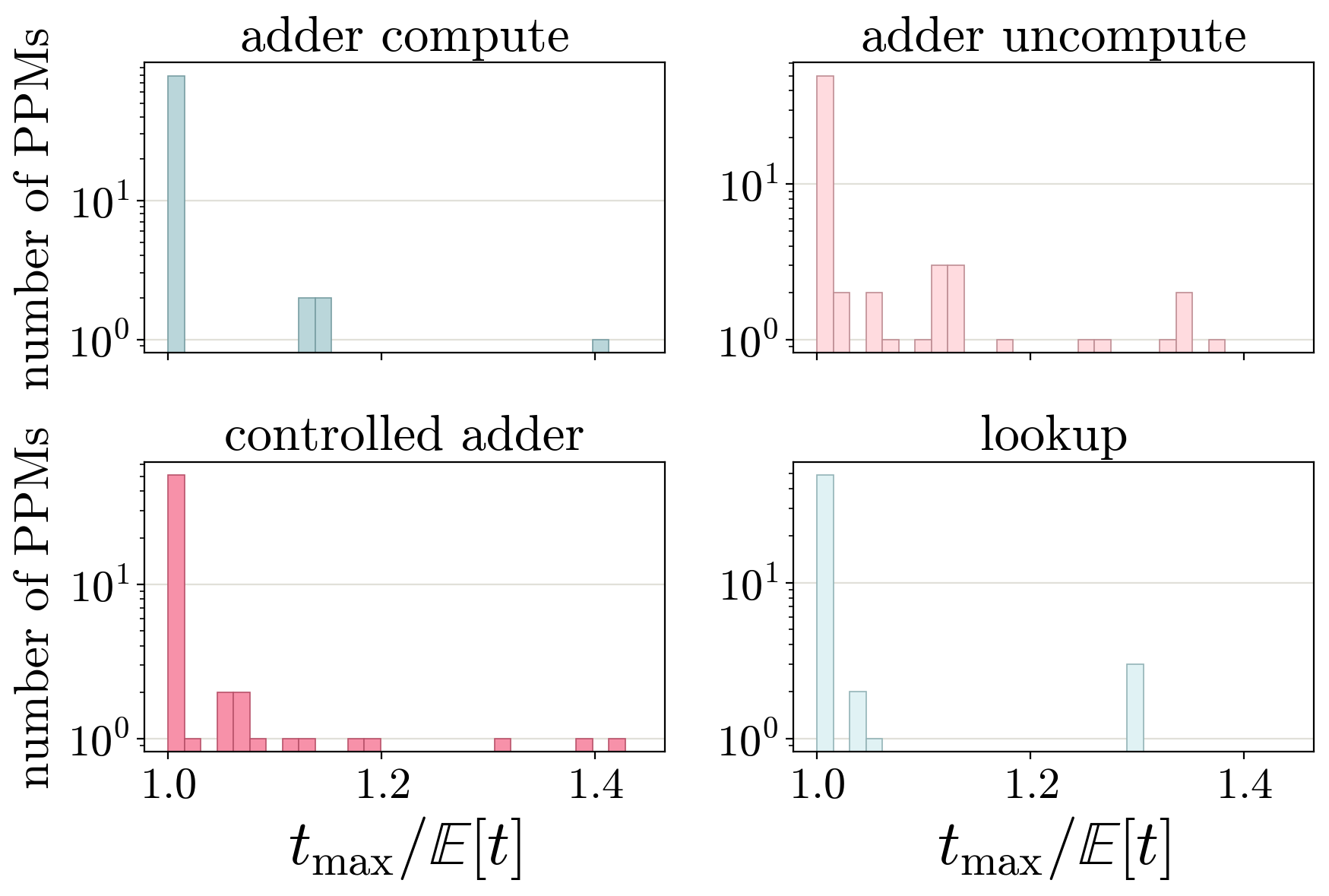}
\caption{Ratio between the longest and average Pauli-product measurement durations in each circuit branch.}
\label{fig:ppm}
\end{figure}

On the other hand, several choices make it pessimistic.
The compiler executes many Pauli-product measurements sequentially, while those with disjoint physical supports and no dependencies could be measured in parallel, as in the trapped-ion architecture of~\citet{Haner2026TrappedIonECDLP}.
For our neutral-atom model, this would also require compatible Tanner graphs and atom movements.
Such parallelism is not included in the present estimate.
Moreover, we select the longest Pauli-product measurement in each branch to obtain a worst-case over the modeled PPM branches.
\Cref{fig:ppm} shows the ratio between the longest case and the average throughout the circuit.
Choosing the average or shortest measurement in each branch would reduce the runtime.

\subsection{Round duration and movement impact}

The baseline ECC estimate has a prohibitively large runtime under the chosen architecture and hardware assumptions.
Its value, however, also lies in the explicit breakdown of the operations and hardware costs that produce it.
In particular, movement dominates the runtime, making the time spent transporting atoms a key target for improving scalability.

Neutral-atom transport is known to be slow in today's platforms.
For simplicity, we use GB codes with Pauli-product measurements built from general CSS gadgets (\cref{sec:ppm-css}) that are not optimized for the GB layout, which leads to long moves.
Transport therefore dominates the round.
We discuss how to reduce its contribution in~\cref{sec:disc-opportunities} in various ways.

At the logical level, circuit rewriting techniques allow to mitigate movement contribution.
For example, \citet{Zhou25} uses GHZ-based CNOT fan-out to keep movement short and local in a transversal logic setting.
Here, in the Pauli-based computation framework, these optimizations do not apply.

We can compare the obtained baseline duration with the space-efficient-architecture estimate of~\citet{Oratomic26} (\cref{tab:literature}), which uses the same algorithmic decomposition but assumes the cycle time instead of computing it.
\citet{Oratomic26} obtain an ECC-256 runtime of approximately $1000$ days and $10{,}000$ qubits.
Our baseline of $51.84$ years is about $19$ times longer.
Two assumptions account for this factor.
First, \citet{Oratomic26} assume a stabilizer-cycle time of $1$~ms, whereas our pipeline computes a mean syndrome-extraction round of $11.7$~ms from successive atom configurations.
This contributes a discrepancy factor of $11.7$.
Second, our Pauli-product measurements use $26$ extraction rounds for the distance-$24$ GB code.
On the other hand, the surgery operations of~\citet{Oratomic26} use approximately $2d/3$ rounds for a distance-$20$ code, which would correspond to $16$ rounds at our distance, a factor of $1.6$.
Rescaling our baseline from $11.7$ ms to $1$ ms per round and from $26$ to $16$ rounds gives roughly $1{,}000$ days, of the same order as their estimate.
This suggests that the timing and round-count assumptions explain much of the difference, although the architectures and compiled circuits also differ.

\begin{table*}[t]
\centering
\scriptsize
\setlength{\tabcolsep}{4pt}
\renewcommand{\arraystretch}{1.15}
\begin{tabular}{@{}lp{0.25\textwidth}p{0.25\textwidth}p{0.25\textwidth}@{}}
\toprule
& \textbf{Pinnacle}~\citep{Iceberg26}
& \textbf{Cain et al.}~\citep{Oratomic26}
& \textbf{This work, GB} \\
\midrule
Hardware model
& generic, no hardware model & neutral atoms & neutral atoms \\
Code
& GB $[[510,16,24]]$
& processor $[[248,10,\leq18]]$, $d\leq20$
& GB $[[510,16,24]]$ \\
Cycle time
  & $\qty{1}{\micro\second}$ or $\qty{1}{\milli\second}$, depending on the platform (assumed)
  & $1\,\mathrm{ms}$ (assumed)
  & $\sim11.7\,\mathrm{ms}$ (pipeline)$^*$ \\
Rounds per surgery/PPM
& $d+2$ & $\sim2d/3$ & $d+2$ \\
Processor logical slots
& $16$ & $10$ & $16$ \\
Transport modeled
& -- & -- & successive atom configurations$^*$ \\
\midrule
ECC-256 runtime
& -- & $\sim1000$ d (space-efficient) & $51.84\,\mathrm{y}^*$ \\
ECC-256 physical qubits
& -- & $9{,}739$ (space-efficient) & $\sim63{,}300$ \\
\bottomrule
\end{tabular}
\caption{Assumptions and results of the GB implementation compared with those of related architectures.
\citep{Iceberg26} is a logical-level estimate with no hardware model, and
\citep{Oratomic26} uses a neutral-atom model with an assumed $1$~ms cycle.
Entries marked with an asterisk ($^*$) come from our pipeline, which computes the timing from the successive atom configurations and physical operations rather than assuming it.
The other entries are taken from the cited works.
Differences between the estimates therefore reflect both the level of the analysis and different choices of code, rounds and processor size.}
\label{tab:literature}
\end{table*}

\subsection{Dominant role of the lookup}

Lookups account for approximately $63\%$ of the GB runtime despite representing only $10\%$ of the original Toffoli count.
This heavy impact is due to the size of the processor.
Indeed the word has to be processed in $20$ chunks and the address sweep has to be repeated for each of them.
The same qualitative effect appears in the space-efficient architecture of Cain et al., where lookups represent about $76\%$ of the runtime~\citep{Oratomic26}.
Their lookup weight is higher than ours because their processor is smaller ($10$ slots instead of $16$ for GB), which increases the number of chunks from $20$ to $37$.
If we were using a $10$-slot processor in our model ($37$ chunks), we would obtain a lookup weight of about $76\%$, in line with their own $76\%$.
The space-efficient label of our computation refers to its number of logical qubits, not to the processor size, which is larger than in~\citep{Oratomic26}.

\subsection{Space--time trade-off}

Most importantly, there is a strong space--time trade-off.
The present architecture uses one small processor and repeatedly moves information between memory and computation.
The balanced ECC architecture of Cain et al.\ reduces its sequential runtime to approximately $264$ days, while its prospective time-efficient architecture reaches approximately $10$ days with about $26{,}000$ physical qubits by exploiting parallel arithmetic and parallel surgery~\citep{Oratomic26}.
Our compiler executes PPMs sequentially and does not exploit Toffoli parallelism.
The factory production rate might allow for it, especially with five factories as in~\citep{Oratomic26}.

The sequential extraction of the $X$ and $Z$ checks on shared ancillas is itself a
space--time choice: it requires $765$ physical qubits per GB block instead of the $1020$
of~\citep{Iceberg26}, but every round then contains two resets, two measurements and two
sets of moves.
Extracting the two types of checks in parallel would trade this space back for a shorter round.

The recent Pinnacle 1.2 release~\citep{Pinnacle12} provides another point of reference on a similar architecture, though for RSA-2048 factoring.
At $p=10^{-3}$ with $d=16$, it reports $58{,}656$ physical qubits and an expected runtime of $30.7$ years for a $1$~ms code cycle.
For comparison, our baseline rescaled to a $1$~ms cycle runs ECC-256 in about $4.4$ years with $63{,}300$ qubits.
This is only a rough comparison, since the application, the code distance ($16$ versus $24$), the number of extraction rounds per Pauli-product measurement ($d+2=18$ versus $26$) and the circuits differ.
Morevover, one should keep in mind the points from~\cref{sec:disc-limits} when comparing the two figures.

Rescaled to a $1$~ms cycle, our baseline runs in about $4.4$ years with $63{,}300$ qubits,
and swapping in the compact memory of~\citep{Oratomic26} would reduce this to about $12{,}450$ qubits at the same runtime.

\begin{figure}[!htbp]
\centering
\includegraphics[width=0.9\columnwidth]{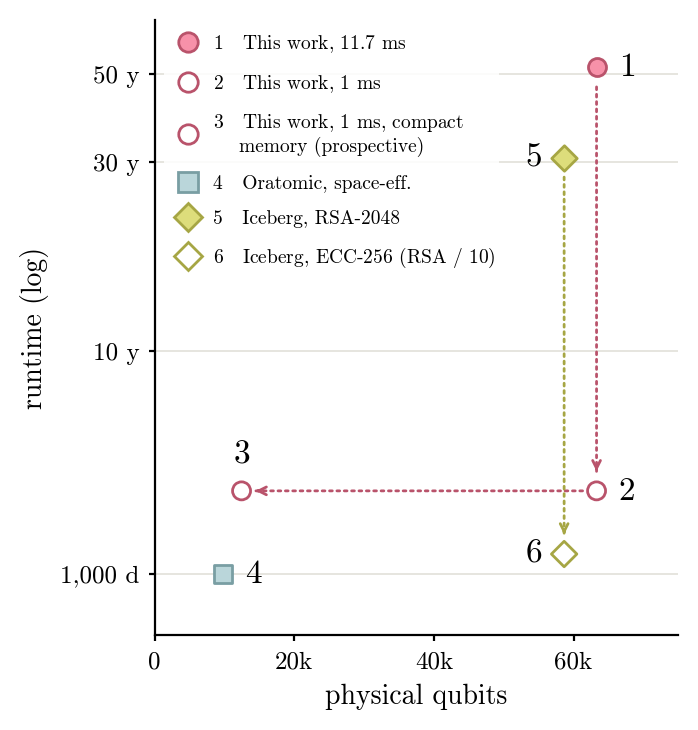}
\caption{Space-time comparison with the literature, for a $1$~ms code cycle unless stated otherwise.
Filled markers are values computed with our pipeline
or published in the cited works.
Hollow markers are estimates derived by rescaling, and have not been simulated.
(1)~Baseline of this work for ECC-256 for the mean syndrome-extraction round of our pipeline.
(2)~Same circuit and qubit count, rescaled to a $1$~ms cycle by dividing the runtime by $11.7$ (runtime assumed proportional to the cycle time).
(3)~Same as (2), but the $75$ GB memory blocks of $765$ qubits ($57{,}375$ qubits) are replaced by a single $[[4350,1224,\leq20]]$ block of~\citep{Oratomic26}, counted with the same $1.5n$ physical qubits per block.
The processor, magic engine and gadgets are unchanged.
Memory is the main space bottleneck of our baseline, and
although our pipeline was not designed around such a code, a more compact memory appears entirely feasible.
The runtime is kept equal to that of (2), but some timings would likely differ, since the syndrome extractors of the
memory code would change.
We have not studied this in detail, and we did not simulate this memory.
This point is a consistency check of our results against the literature, and a direction for future work.
(4--7)~ECC-256 estimates of~\citep{Oratomic26}: space-efficient, balanced, and time-efficient with $P=20$ and $P=130$ Toffolis executed in parallel.
(8)~RSA-2048 estimate of~\citep{Pinnacle12}  and (9)~assumed ECC-256 point at the same qubit count, taken an approximate factor of $10$ below the RSA-2048 runtime, based on logical requirements}
\label{fig:literature}
\end{figure}

\Cref{fig:literature} places these estimates in the space-time plane.

\subsection{Runtime improvement opportunities}
\label{sec:disc-opportunities}

Motivated by the analysis and results from~\cref{sec:estimation-framework,sec:results}, we construct the simplified model below, making it possible to study the sensitivity of the baseline costs obtained above to changes across the algorithm, code, circuit, layout, and hardware layers.
We build it in three steps.

First, we estimate the total runtime by multiplying the duration of each circuit unit by the number of times it is executed and summing over all unit types.
Here, $\mathcal{J}=\{\mathrm{adder},\mathrm{controlled}\ \mathrm{adder},\mathrm{lookup}\}$.
The runtime of a building block $j$ is its number of occurrences $N_j$ times the duration $C_j$ of one occurrence:
\begin{equation}
t_{\mathrm{full}} \sim \sum_{j\in\mathcal{J}}
\textcolor{scenarioAlgorithm}{N_j}\,C_j .
\label{eq:full-runtime-model}
\end{equation}

Second, in one occurrence, each of the $N_{\mathrm{PPM},j}$ Pauli-product measurements takes $r$ syndrome-extraction rounds of duration $t_{\mathrm{round},j}$.
The classical reaction steps add $N_{\mathrm{steps,reaction}}\tau_{\mathrm{reaction}}$:
\begin{equation}
C_j = \textcolor{scenarioCircuits}{N_{\mathrm{PPM},j}}\,\textcolor{scenarioCode}{r}\,t_{\mathrm{round},j}
+ \textcolor{scenarioHardware}{N_{\mathrm{steps,reaction}}\tau_{\mathrm{reaction}}} .
\end{equation}

Third, each round resets the ancillas ($\tau_{\mathrm{reset}}$) and measures them ($\tau_{\mathrm{meas}}$) once for the $X$ checks and once for the $Z$ checks,  and applies  $N_{\mathrm{mom,CNOT},j}$ moments of CNOTs in total.
Between two moments, atoms are transported over a distance of at most
$L_{\max}$ in a time $\sqrt{6L_{\max}/a}$ at acceleration $a$~\citep{Zhou25}.
We neglect the CNOT gate time, which is only $0.2\%$ of the runtime
(\cref{fig:overviewgb}):
\begin{equation}
t_{\mathrm{round},j} \simeq
2\,\textcolor{scenarioHardware}{\tau_{\mathrm{reset}}}
+ \textcolor{scenarioCode}{N_{\mathrm{mom,CNOT},j}}\,
\textcolor{scenarioHardware}{\sqrt{\frac{6\,\textcolor{scenarioLayout}{L_{\max}}}{a}}}
+ 2\,\textcolor{scenarioHardware}{\tau_{\mathrm{meas}}} .
\end{equation}
In the pipeline, $L_{\max}$ is evaluated per moment (\cref{eq:round}), so these equations are a simplified form of the computed schedule.

The parameters are grouped according to their origin:
\textcolor{scenarioAlgorithm}{algorithmic quantities},
\textcolor{scenarioCode}{code parameters},
\textcolor{scenarioHardware}{hardware parameters},
\textcolor{scenarioLayout}{layout parameters}, and
\textcolor{scenarioCircuits}{logical subroutine-circuit costs}.
The illustrative cumulative scenario is summarized in~\cref{tab:ecc-runtime-reduction}.
The assumptions behind each row and the corresponding figure (\cref{fig:cumulative}) are given in~\cref{app:footprint}.

\begin{table}[ht]
\centering
\scriptsize
\setlength{\tabcolsep}{2pt}
\renewcommand{\arraystretch}{1.2}
\begin{tabular}{@{}
>{\raggedright\arraybackslash}p{1.65cm}
>{\raggedright\arraybackslash}p{\dimexpr\linewidth-4.75cm-6\tabcolsep\relax}
>{\centering\arraybackslash}p{1.1cm}
>{\centering\arraybackslash}p{2cm}
@{}}
\toprule
\textbf{Leverage}
& \textbf{Strategy}
& \textbf{Runtime}
& \shortstack{\textbf{Physical}\\\textbf{qubits}\\{\tiny (vs.\ baseline)}} \\
\midrule
\textbf{1.} Baseline
& Current distance-$24$ GB architecture.
& $\mathbf{52\ \mathrm{yr}}$
& \shortstack{$63{,}300$\\{\tiny baseline}} \\

\textbf{2.} \textcolor{scenarioCode}{Code}\newline
(rounds)
& Reduce repeated QEC rounds from $26$ to $16$.
& $\mathbf{32\ \mathrm{yr}}$
& \shortstack{$63{,}300$\\{\tiny $+0\%$}} \\

\textbf{3.} \textcolor{scenarioHardware}{Hardware}
& Reduce reset and measurement times by an illustrative factor of $10$.
& $\mathbf{\sim27\ \mathrm{yr}}$
& \shortstack{$63{,}300$\\{\tiny $+0\%$}} \\

\textbf{4.} \textcolor{scenarioLayout}{Layout}
& Reduce the characteristic transport distance,
$L_{\max}\rightarrow L_{\max}/2$.
& $\mathbf{\sim19\ \mathrm{yr}}$
& \shortstack{$63{,}300$\\{\tiny $+0\%$}} \\

\textbf{5.} \textcolor{scenarioCode}{Code}\newline
(weight)
& Reduce the Tanner-graph maximum check weight from $26$ to
$\sim6$ with cellulation.
& $\mathbf{4.9\ \mathrm{yr}}$
& \shortstack{$\lesssim65{,}200$\\{\tiny $\lesssim+3\%$}} \\

\textbf{6.} \textcolor{scenarioCircuits}{Logical circuits}
& Use Bell teleportation to parallelize circuit
blocks~\citep{BroadbentKashefi2009}.
& $\mathbf{180\ \mathrm{d}}$
& \shortstack{$\sim101{,}900$\\{\tiny $\sim+61\%$}} \\

\textbf{7.} \textcolor{scenarioCode}{Fast lifted surgery}
& Use fast (lifted) surgery to reduce the number of repetitions to
$O(1)$~\citep{BerentCohenQuintavalle2026Lifted}.
& $\mathbf{18\ \mathrm{d}}$
& \shortstack{$\sim322{,}800$\\{\tiny $\sim+410\%$}} \\
\bottomrule
\end{tabular}
\caption{Illustrative cumulative runtime reduction for GB ECC-256.
Each row is applied on top of the previous ones and assumes that the
improvement preserves the required logical success probability.
Rows are ordered so that the levers that need no extra qubits come first.
The mean round duration goes from $11.7$~ms (baseline) to $1.8$~ms
after row 5.
The factors are assumptions, not pipeline outputs, and their
justification is given in \cref{app:footprint}.
The runtimes of rows 3 and 4 are estimated from the breakdown of the
baseline round.
The reaction time of the baseline circuits ($\sim6.5$ days in total)
is not shortened by any row, and makes up about a third of the runtime
of row 7.
Physical-qubit totals are estimated from the indicated increases relative
to the $63{,}300$-qubit baseline and rounded to the nearest hundred.
The additional qubits come mostly from magic engines and processors
needed to meet the higher $\ket{T}$-state demand.
Details are given in \cref{app:footprint}.}
\label{tab:ecc-runtime-reduction}
\end{table}

Rows 3--5 together move the mean round from $11.7$~ms to $1.8$~ms, so toward the $1$~ms assumed by~\citet{Oratomic26}.
Because transport is about $82\%$ of the baseline round, the hardware lever on reset and measurement gives only $\sim1.2\times$ on its own, and $\sim1.7\times$ once cellulation has shortened the transport.
Our analysis makes explicit the type of improvements that could contribute to reaching such a duration, rather than assuming it directly.

Since the transport time scales as $\sqrt{L_{\max}/a}$, halving $L_{\max}$ (row 4) has the same effect as doubling $a$, so that row also indicates what progress on the acceleration
would bring.
Because movement is about $82\%$ of the round, faster atom transport, provided that atom
loss and heating remain acceptable, would clearly be valuable.

We would like to highlight that none of the levers of~\cref{tab:ecc-runtime-reduction} acts on the value acceleration $a$, which we keep at the fixed value from~\citep{Zhou25}.
This conservative approach to hardware improvements related to atom movement makes our estimates cautious and probably not representative of what will be possible.

Since faster execution generally has to be paid for in space, \cref{tab:ecc-runtime-reduction} also gives a rough estimate of the extra physical qubits each strategy would require relative to the $63{,}300$-qubit baseline.
Rows 2–4 need no additional qubits.
Rows 5–7 add gadget ancillas and magic engines, up to $\sim +410\%$ for row 7 (derived in \cref{app:footprint}).

The~\cref{tab:ecc-runtime-reduction} scenario estimates the runtime and space sensitivity to each assumed improvement.
Each row assumes a substantial improvement that has not been demonstrated end to end on the architecture considered here, and the improvements are not independent.
For example, reducing the number of syndrome rounds is only useful if the logical error rate remains sufficiently low.
Some of them come with a high space cost, as seen in \cref{app:footprint}.
The last row is the clearest example: its gain in runtime is bought mainly with magic engines, and it assumes that lifted surgery exists for the precise code instances used in this work~\citep{BerentCohenQuintavalle2026Lifted}.

\section{Outlooks}

Having studied for a specific application how logical circuits map to hardware timings on reconfigurable neutral-atom arrays, we see several future directions toward practical execution costs.

First, lower-level and refined accounting of physical execution costs would give more reliable estimates.
This includes:
more explicit atomic schedules, taking into account the constraints imposed by the controlling technology such as acousto-optic deflectors or spatial light modulators;
numerical guarantees of QEC performance, accounting for the concrete PPM syndrome extraction circuits, their decomposition on the hardware architecture, and the neutral-atom platform noise model;
and more details on magic factory execution.

Second, outstanding progress in the field has been pointing at much cheaper fault-tolerant schemes.
Code-level techniques, such as more efficient logical operations~\citep{maskara2026efficient} or lifted surgery~\citep{BerentCohenQuintavalle2026Lifted}, could further reduce PPM costs.
Algorithmic and circuit-level improvements, as explored for trapped-ion architectures~\citep{Haner2026TrappedIonECDLP}, could reduce the cost of sequential execution of circuits while keeping the processor small.
Our breakdown also reinforces transport distance, number of extraction rounds and gadget weight as targets for optimization (\cref{sec:disc-opportunities}).

\begin{acknowledgements}
Diane Zink is grateful to the QMI master’s program at Institut Polytechnique de Paris and to Pasqal for providing the internship opportunity that led to this work.
We would like to extend special thanks to Evan Philip for following our work and providing valuable guidance and support throughout the project.
We are grateful to Philippe Faist and Paul Hilaire for insightful discussions and reviews that helped shape this work.
\end{acknowledgements}

\bibliography{references}

\appendix
\clearpage
\section*{Appendices}
\appendix
\crefalias{section}{appendix}

\section{PPM gadgets for CSS codes}
\label{sec:ppm-css}

\subsection{General method}
\label{sec:general-method}
Techniques for constructing gadgets to measure Pauli products in CSS codes are described in Refs.~\cite{Cross24qldpcSurgery,Webster25}. To make this work self-contained, we provide a digest of the relevant extractor theory and explain how these methods work. Readers interested in further details are referred to those references.

The goal is to measure the eigenvalue of a state on some logical qubits with respect to an operator of the form
\[
L=i^{|I\cap J|} \left(\prod_{i\in I}X_i\right)
\left(\prod_{j\in J}Z_j\right)
\]
For example, suppose we want to measure a logical operator acting on physical qubits of the form
\[
L=\prod_i X_{q_i},
\]
where $\{q_i\}_i$ is the support of $L$, i.e. the set of physical qubits on which $L$ acts.
Denote by $S_L=\{S_j\}$ the subset of $Z$-type checks acting non trivially on $\supp(L)$.

 As described in Ref.\cite{Cross24qldpcSurgery}, the first two steps are the following:
\begin{enumerate}
\item For each check $S_j \in S_L$, create a corresponding
qubit, $\kappa_j$ , in the gadget and add $\kappa_j$ to the support of
$S_j$.
\item For each qubit $q_i \in \supp(L)$, create a corresponding $X$-type check, $\chi_i$, in the gadget. Add $q_i$ to the
support of $\chi_i$. For each j, add $\kappa_j$ to the support of $\chi_i$ iff $q_i$ is in the support of $S_j$.
\end{enumerate}

\begin{figure}[ht]
\centering
\includegraphics[scale=0.15]{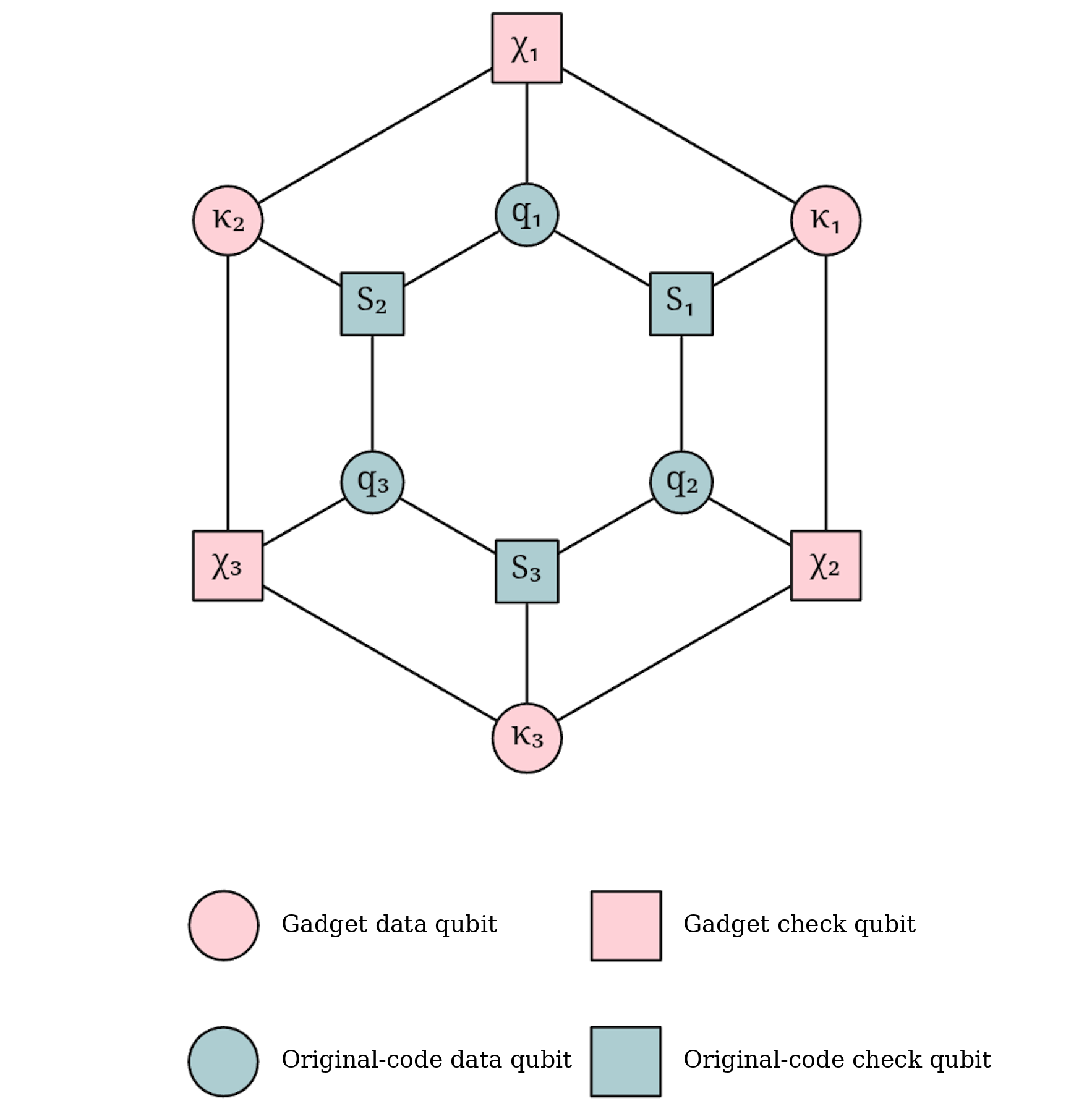}
\caption{Illustrative measurement gadget after the first two construction steps.
Circles represent qubits and squares represent checks.
Only connections relevant to the support of $L$ are shown.
This is not a complete GB-code Tanner graph.}
\label{fig:gadget-without-z}
\end{figure}

Consider an illustrative operator $L=X_{q_1}X_{q_2}X_{q_3}$.
The three $Z$-type checks $S_1,S_2,S_3$ overlap its support on $\{q_1,q_2\}$, $\{q_1,q_3\}$ and $\{q_2,q_3\}$, respectively.
They may also act on data qubits outside the support of $L$, which are omitted from the figures.
The gadget after the first two construction steps is shown in \cref{fig:gadget-without-z}.

The final construction step adds $Z$-type gadget checks whose supports correspond to a basis of $\ker(H_{X,\mathrm{gadget}})$, where $H_{X,\mathrm{gadget}}$ is the parity-check matrix of the new $X$-type checks $\{\chi_i\}$ restricted to the gadget qubits $\{\kappa_j\}$.
The number of added checks is therefore $\dim\ker(H_{X,\mathrm{gadget}})$.
When the matrix has rank $\wt(L)-1$, this number is $|S_L|-\wt(L)+1$.

\begin{figure}[ht]
\centering
\includegraphics[width=0.5\textwidth]{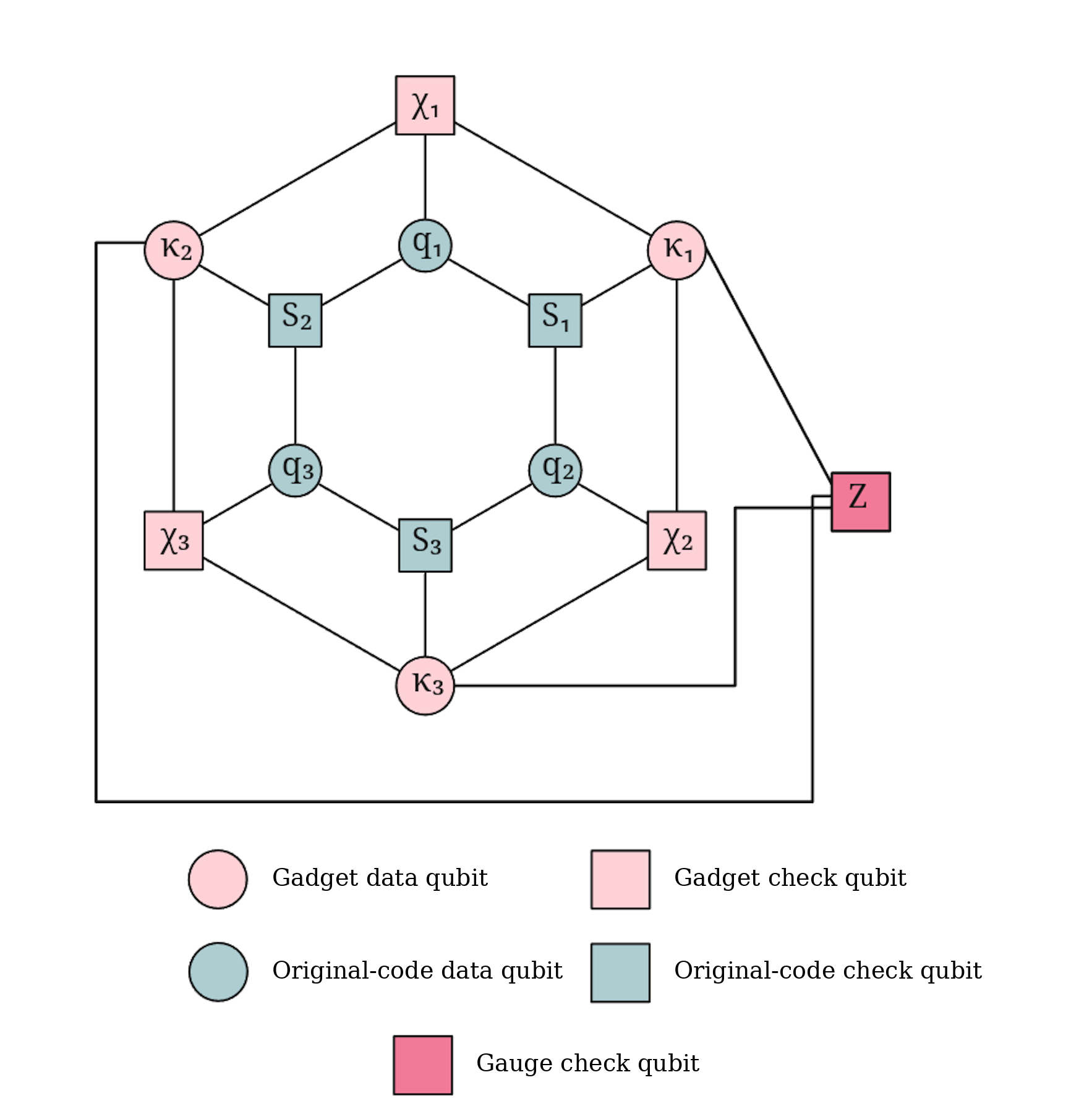}
\caption{Completed gadget for the same illustrative example.
The added $Z$-type check is connected to all three gadget qubits, as specified by the kernel of $H_{X,\mathrm{gadget}}$.}
\label{fig:gadget-with-z-example}
\end{figure}

For the example above, the matrix is
\[
H_{X,\mathrm{gadget}}=
\begin{pmatrix}
1 & 1 & 0\\
1 & 0 & 1\\
0 & 1 & 1
\end{pmatrix},
\]
where rows correspond to $\chi_1,\chi_2,\chi_3$ and columns to
$\kappa_1,\kappa_2,\kappa_3$. Over $\mathbb{F}_2$,
\[
\ker(H_{X,\mathrm{gadget}})
=\Vect\left\{
\begin{pmatrix}
1\\1\\1
\end{pmatrix}
\right\}.
\]
We therefore add one $Z$-type gadget check connected to all three gadget
qubits, as shown in \cref{fig:gadget-with-z-example}.

The measurement outcome of $L$ is obtained from the product of the
measurement outcomes $x_i$ of the gadget checks $\chi_i$:
\[
\outcome(L)=\prod_i x_i.
\]

For the $Z$-type operators, all the reasoning above applies by swapping $X$ and $Z$.

\subsection{Generalizing to any logical operator using seed operators}

Using the symmetries of the code, it is possible to have only a few gadgets of some well-chosen logical operators, "seed" operators, to implement any logical operator \cite{Cross24qldpcSurgery, Webster25}.
For the GB code, this comes from the cyclic structure of its construction.
Simultaneous cyclic shifts of both sectors (left and right) of the GB code do not change the stabilizer structure.
These shifts are thus in the group of automorphisms $G$ of the code.
In particular, they keep the Tanner graph invariant.
Define the logical orbit of a logical operator $L$ as the following set:
\[
O_G(L) = \{ \overline{g(L)} \mid g \in G \}
\]
In other words, it is the set of all logical operators that can be reached by actions of elements of $G$ on $L$.
Concretely if we take a logical operator $L$ and we apply cyclic shifts on its support qubits, we get to an operator $L'$ in the orbit of $L$.
And $L$ is called a "seed operator".

Building the gadget of a logical operator is entirely defined by the Tanner graph.
And automorphisms leave the Tanner graph invariant (up to renaming of qubits).
So building the gadget for $L$ is also building the gadget for any logical operator in its orbit.
And therefore we only need to have enough seed operators to reach all the logical operators we might need.
A set of seed operators $\mathcal{L}$ is said to be a "complete seed set" under $G$ if:
\[
\Bigl\langle \bigcup_{L \in \mathcal{L}} O_G(L) \Bigr\rangle = \bar{P}
\]
where $\bar{P}$ is the Pauli group and $\langle\cdot\rangle$ denotes the generated group.
In other words, a set of seed operators is complete if every Pauli operator is a product of operators taken from these orbits.

\subsection{Implementing the gadgets in practice}

For the GB code we focus on in the study, the seed operators are logical operators
\[
\bar{X}_1,\quad \bar{X}_9,\quad \bar{Z}_1,\quad \bar{Z}_9,
\]
whose orbits span all one-qubit logical operators on the code, namely
\[
\bar{X}_1,\dots,\bar{X}_{16}
\]
and similarly for the logical $Z$ operators.

We first construct the generalized bicycle code used in Pinnacle~\citep{Iceberg26}.
The code has $2\ell$ physical qubits, split into two sectors:
\[
    \{0,\dots,\ell-1\}
    \qquad \text{and} \qquad
    \{\ell,\dots,2\ell-1\}.
\]

For each seed operator, we apply the gadget-construction recipe to build the extended Tanner graph allowing its measurement.
We use the method from \cite{Cross24qldpcSurgery} described in \cref{sec:general-method}.
The first two steps are direct: we go through the relevant checks and qubits and select the appropriate indices. The third step is more involved, since it requires finding a basis of $\ker(H_{X,\mathrm{gadget}}).$
The $X$-type gadget checks alone define the $X$ part of the gadget code. To complete the CSS gadget, we add $Z$-type checks that commute with all the $\chi_i$. A $Z$-type gadget check is specified by a binary vector $v$
on the gadget qubits $\{\kappa_j\}$. It commutes with all the $X$-type gadget checks if and only if
\[
    H_{X,\mathrm{gadget}} v = 0 \pmod 2.
\]
Therefore, the $Z$-type gadget checks are chosen from
\[
    \ker(H_{X,\mathrm{gadget}}).
\]
We compute this kernel using binary Gaussian elimination.
Each basis vector defines one $Z$-type gadget check:
\[
    v = (v_1,\dots,v_{|S_L|})
    \quad \longrightarrow \quad
    Z(v) = \prod_{j : v_j = 1} Z_{\kappa_j}.
\]
The construction is summarized in \cref{alg:seed-gadget-matrix}.
\begin{figure}[t]
\refstepcounter{algorithm}
\label{alg:seed-gadget-matrix}

\noindent\textbf{Algorithm~\thealgorithm:}
Matrix construction of gadgets for seed operators

\smallskip
\begin{algorithmic}[1]
\Require Binary check matrices $H_X,H_Z$, seed operators
         $\mathcal L$
\Ensure Extended check matrices
        $H_X^{\mathrm{ext}},H_Z^{\mathrm{ext}}$

\State $H_X^{\mathrm{ext}}\gets H_X$
\State $H_Z^{\mathrm{ext}}\gets H_Z$

\For{each seed operator $L\in\mathcal L$}
    \State Determine the gadget qubits, new $X$-checks, and
           connection sets $A_i,B_i,C_a,D_a$ using the
           construction of \cref{sec:general-method}

    \State Initialize $A,B,C,D$ as zero matrices
    \For{each existing $X$-check $i$}
        \For{each $\kappa_j\in A_i$}
            \State Set $A_{ij}\gets 1$
        \EndFor
    \EndFor
    \For{each existing $Z$-check $i$}
        \For{each $\kappa_j\in B_i$}
            \State Set $B_{ij}\gets 1$
        \EndFor
    \EndFor
    \For{each new $X$-check $\chi_a$}
        \For{each existing qubit $k\in C_a$}
            \State Set $C_{ak}\gets 1$
        \EndFor
        \For{each gadget qubit $\kappa_j\in D_a$}
            \State Set $D_{aj}\gets 1$
        \EndFor
    \EndFor

    \State $M\gets\begin{pmatrix}A\\D\end{pmatrix}$
    \State Compute $R\gets\RREF(M)$ over
           $\mathbb F_2$
    \State Construct a basis
           $\{v^{(1)},\ldots,v^{(s)}\}$ of $\ker(M)$
           from $R$
    \State Form $K$ with rows $(v^{(a)})^\top$

    \State $H_X^{\mathrm{ext}}\gets
           \begin{pmatrix}H_X^{\mathrm{ext}}&A\\C&D\end{pmatrix}$
    \State $H_Z^{\mathrm{ext}}\gets
           \begin{pmatrix}H_Z^{\mathrm{ext}}&B\\0&K\end{pmatrix}$
\EndFor

\Return $H_X^{\mathrm{ext}},H_Z^{\mathrm{ext}}$
\end{algorithmic}
\end{figure}
At the end of this construction, we obtain a matrix containing the extended $H_X$ and $H_Z$ matrices for the code system with all seed-operator gadgets included.

\subsection{Bridging gadgets}

\begin{figure}[ht]
\centering
\includegraphics[width=0.6\columnwidth]{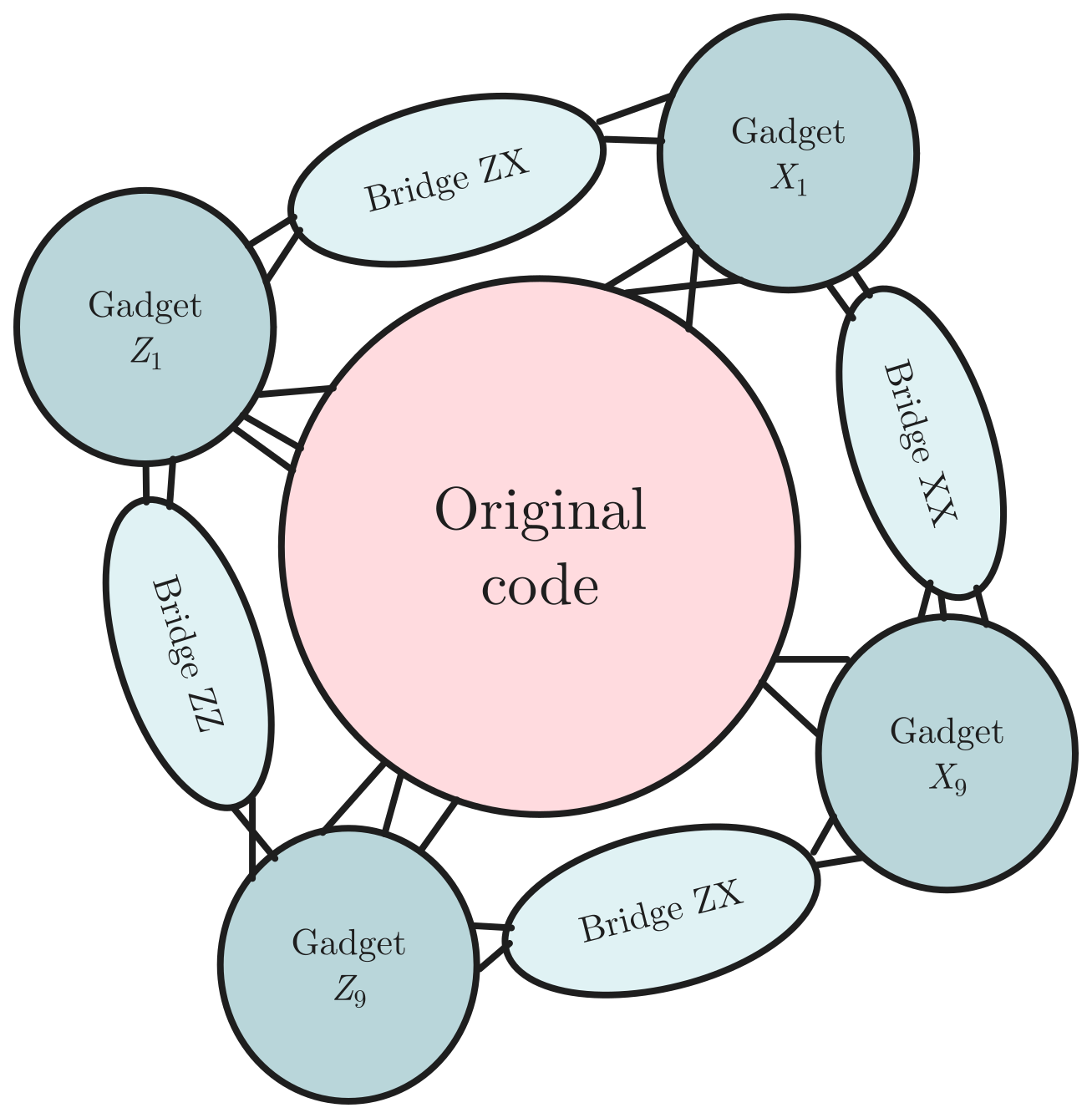}
\caption{Memory code equipped with the extraction gadgets and bridges. There are four seed operators for the GB instance we studied, $\bar{X}_1$, $\bar{X}_9$, $\bar{Z}_1$ and $\bar{Z}_9$. An extended system allowing the measurement of any product of Paulis contains one gadget for each of these seed operators.
The wiring is illustrative and depends on the Pauli-product measurement being implemented.}
\label{fig:memory-gadgets-bridges}
\end{figure}

Now assume that two logical gadgets have already been constructed using the method described earlier.
Cross \emph{et al.} \cite{Cross24qldpcSurgery} introduce bridge qubits and bridge gauge checks to measure products of logical operators.
An overview of the memory code equipped with the four seed-operator extraction gadgets and their bridges is shown in \cref{fig:memory-gadgets-bridges}.
The additional gauge checks correspond to the kernel of an enlarged
constraint matrix
\[
\Gamma=
\begin{pmatrix}
F_1^{\top} & 0 & S_1\\
0 & F_2^{\top} & S_2
\end{pmatrix},
\]
where
\[
F_1 = H_Z(\mathrm{gadget}~1),
\qquad
F_2 = H_Z(\mathrm{gadget}~2),
\]
and where $S_1$ and $S_2$ encode the chosen links between the bridge and the two gadgets.

We first consider bridges between two measurement gadgets associated
with logical operators of the same type, namely $X$-$X$ or
$Z$-$Z$ products.
Let $L_1$ and $L_2$ denote the logical
operators, and let $V^{(1)}_{j_1}$ and $V^{(2)}_{j_2}$ be the
selected sets of checks in the two gadgets. Introduce a set $B$
of bridge data qubits, with
\[
|B| = \min\bigl(\wt(L_1),
                 \wt(L_2)\bigr).
\]
Equivalently, for the selected layers considered here,
\[
|B| = \min\bigl(|V^{(1)}_{j_1}|,|V^{(2)}_{j_2}|\bigr).
\]
Each bridge qubit is connected to one previously unused check in
each gadget. If the selected check sets have different cardinalities,
the remaining checks on the larger side are left unlinked. This
construction leaves the existing gadget checks unchanged and adds
only bridge data qubits and bridge checks.

The connections between the bridge qubits and the selected checks are
encoded by binary matrices $S^{(1)}$ and $S^{(2)}$. The rows of
$S^{(i)}$ are indexed by checks in $V^{(i)}_{j_i}$, and its
columns are indexed by bridge qubits. An entry is equal to one if
and only if the corresponding check and bridge qubit are connected.
For example, one may have
\[
S^{(1)} =
\begin{array}{c|cc}
                 & b_1 & b_2 \\
\hline
V_{1,1}(1) & 0 & 0 \\
V_{1,1}(2) & 0 & 1 \\
V_{1,1}(4) & 1 & 0
\end{array}
\qquad
S^{(2)} =
\begin{array}{c|cc}
                 & b_1 & b_2 \\
\hline
V_{1,2}(1) & 0 & 1 \\
V_{1,2}(3) & 1 & 0
\end{array}.
\]

Let $F_i$ denote the constraint matrix for gadget $i$, with rows
indexed by its selected checks and columns indexed by its data
qubits. The enlarged constraint matrix is
\[
\Gamma =
\begin{pmatrix}
F_1 & 0   & S^{(1)} \\
0   & F_2 & S^{(2)}
\end{pmatrix}.
\]
All linear algebra is performed over $\mathbb F_2$. A candidate
bridge gauge check is represented by a vector
\[
v =
\begin{pmatrix}
v_1 \\
v_2 \\
v_B
\end{pmatrix}
\in \ker(\Gamma),
\]
where $v_i$ specifies its support on the data qubits of gadget
$i$, and $v_B$ specifies its support on the bridge qubits. The
kernel condition is equivalent to
\[
F_1 v_1 = S^{(1)}v_B,
\qquad
F_2 v_2 = S^{(2)}v_B.
\]

For the same-type construction, a convenient basis for the bridge
projections is
\[
v_B^{(i)} = \hat e_i + \hat e_{i+1},
\qquad i=1,\ldots,|B|-1,
\]
where $\hat e_i$ is the $i$-th standard basis vector. Thus, in
this construction, there are $|B|-1$ independent bridge checks.
For each $v_B^{(i)}$, a corresponding kernel vector determines
the support of the associated check on the two gadgets.

As an example, consider the gadget matrices
\[
F_1 =
\begin{array}{c|cc}
& C_{1,1}(1) & C_{1,1}(3) \\
\hline
V_{1,1}(1) & 1 & 1 \\
V_{1,1}(2) & 0 & 1 \\
V_{1,1}(4) & 0 & 1
\end{array}
\]
\[
F_2 =
\begin{array}{c|cccc}
& C_{1,2}(1) & C_{1,2}(2) & C_{1,2}(3) & C_{1,2}(4) \\
\hline
V_{1,2}(1) & 1 & 0 & 1 & 0 \\
V_{1,2}(3) & 0 & 1 & 0 & 1
\end{array}.
\]
For $v_B=(1,1)^\top$, the corresponding equations admit the
solutions
\[
v_1 =
\begin{pmatrix}
1 \\ 1
\end{pmatrix},
\qquad
v_2 =
\begin{pmatrix}
1 \\ 1 \\ 0 \\ 0
\end{pmatrix}.
\]
These vectors specify the remaining links between the bridge check
and the data qubits of the two gadgets.

We next consider $X$-$Z$ and $Z$-$X$ products. When the
supports of the two logical operators are disjoint, the same-type
construction can be adapted by introducing the same numbers of
bridge data qubits and bridge checks, and by connecting them
pairwise as above. The links to the gadget data are again obtained
from the kernel equations, with one gadget constraint matrix of
$X$-type and the other of $Z$-type.

When the supports overlap, the construction must account for the
shared physical qubits.
Cross \emph{et al.} considers the case of a single overlap,
\[
\supp(X)\cap\supp(Z)
= \{q_\star\}.
\]
On $q_\star$, the product has $Y$-type support, up to a phase.
The overlap is handled separately by introducing a mixed-type check,
denoted $q_1$, that couples the two measurement systems.

Let $B=\{b_1,\ldots,b_{|B|}\}$ be the set of bridge data qubits.
Each bridge qubit is connected to one check in $V^X_1$ and one
check in $V^Z_1$. These connections are recorded in the binary
matrices $S^X$ and $S^Z$, respectively.

The enlarged constraint matrix takes the form
\[
\Gamma =
\begin{pmatrix}
f^{Z\top} & f^{X\top} & 0 \\
F^{Z\top} & 0          & S^Z \\
0          & F^{X\top} & S^X
\end{pmatrix}.
\]
A candidate bridge gauge check is represented by
\[
v =
\begin{pmatrix}
v_X \\
v_Z \\
v_B
\end{pmatrix}
\in \ker(\Gamma).
\]
Here $v_X$ selects the $C^X_1$ qubits appearing with $X$,
$v_Z$ selects the $C^Z_1$ qubits appearing with $Z$, and
$v_B$ selects the bridge qubits, which also appear with $X$.
The equation $\Gamma v=0$ is equivalent to
\begin{align*}
f^{Z\top}v_X +& f^{X\top}v_Z = 0, \qquad
F^{Z\top}v_X + S^Z v_B = 0,\\
&F^{X\top}v_Z + S^X v_B = 0.
\end{align*}

And then the first equation imposes the compatibility condition associated
with the mixed-type check $q_1$.

\section{Footprint of the improvement scenarios}
\label{app:footprint}

\begin{figure}[!htbp]
\centering
\includegraphics[width=\columnwidth]{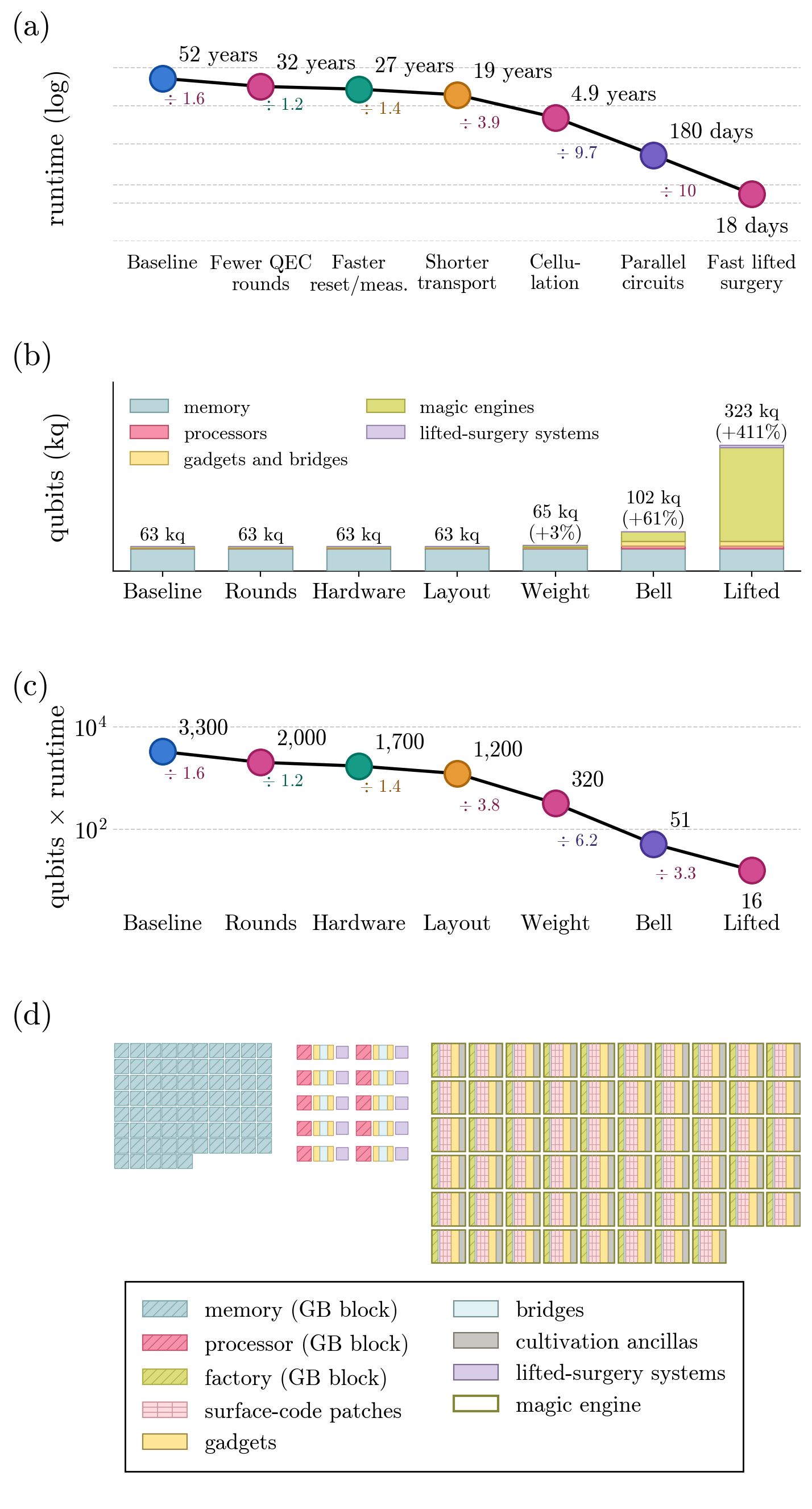}
\caption{Illustrative scenario of \cref{tab:ecc-runtime-reduction}, with the improvements applied cumulatively.
(a) Runtime of the ECC-256 computation, on a log scale. Each dot is one row of the table.
(b) Number of physical qubits, by component.
(c) Physical space-time volume of each step, i.e.\ the number of physical qubits of (b) times the runtime of (a), on a log scale.
The logical volume $Q\times N$ is the same at every step, so a decrease is a net gain and a flat segment a pure space--time trade.
(d) Schematic block view of the last row, with areas proportional to the number of physical qubits and one GB block ($765$ qubits) as the unit.
It contains $75$ memory blocks, $10$ processing units (processor block, gadgets and bridges, and a lifted-surgery system), and $58$ magic engines, each drawn as in
\cref{fig:gb-generated-layout}(a).
It shows the blocks of the assumed final state, not a layout optimized by the pipeline, and the overhead of cellulation is not drawn separately.
Compared to \cref{fig:gb-generated-layout}, the main space bottleneck, previously the memory, is now the magic engines.}
\label{fig:cumulative}
\end{figure}

This appendix justifies the assumptions behind the scenario of \cref{tab:ecc-runtime-reduction}, derives its extra physical qubits, and shows the scenario in \cref{fig:cumulative}.
These assumptions are prospective: they are not pipeline outputs, and each one is a hypothesis about an improvement that has not been demonstrated on this architecture.

We first state what each improvement assumes.
\begin{itemize}
\item \textbf{Code (rounds):} Cain et al.\ use about $2d/3$ rounds per surgery operation, a choice that approximately minimizes the total logical error rate~\citep{Oratomic26}.
They simulate it for the processor code of their architecture, and find surgery error rates within an order of magnitude of the idling failure rate.
For $d=24$ this is $16$ rounds, the value we use.
We have not verified this for the GB code, so this lever assumes that the logical error rate remains acceptable.
\item \textbf{Hardware:} We assume an illustrative factor of $10$ reduction of the reset and measurement times, which is not
tied to a specific experimental result.
Since reset and measurement are $\sim17\%$ of the baseline round, this lever gives little on its own and matters mainly once the transport has been shortened.
\item \textbf{Layout.} Our layout is not optimized.
It always leaves space for gadgets and bridges, even when a PPM uses none.
Placing the gadgets vertically instead of horizontally would halve the distance an ancilla travels along a gadget, and we take a reduction of $L_{\max}$ by a factor of $2$ as an illustration.
\item \textbf{Code (weight):}  Our extended checks reach weight $26$ (\cref{tab:codes}), against $6$ for the code itself.
This is due to the unstructured gauge checks of the gadgets and bridges, which are not constrained to have low weight.
Cellulation~\citep{Cross24qldpcSurgery} reduces the weight of these checks, at the price of additional ancilla qubits.
We take a weight of $\sim6$, which reduces the number of CNOT moments per round and therefore the transport time, and we add $\lesssim3\%$ qubits for the extra ancillas.
Techniques like in \cite{maskara2026efficient} could also be used.
\item \textbf{Logical circuits:} Bell teleportation is a known technique for parallelizing blocks of a circuit~\citep{BroadbentKashefi2009}.
Bell pairs are prepared in advance and used to teleport information between blocks that then run in parallel.
Each teleportation requires classical corrections that depend on measurement outcomes, and therefore a reaction time.
We neglect these additional reaction times.
Indeed, at $1$~ms each, they are small compared with the $\sim29$~ms of a Pauli-product measurement at this stage, and they are needed only where blocks are connected.
The reaction steps already present in the baseline circuits ($\sim6.5$ days in total) are kept, and we do not let the parallelism shorten them.
We apply it to computation blocks, which we parallelize ten by ten.
\item \textbf{Fast surgery:} Lifted surgery measures a logical operator in a
single round of syndrome extraction.
It applies to Abelian group-algebra codes, which include GB codes~\citep{BerentCohenQuintavalle2026Lifted}.
It relies on relations between the checks of the Tanner graph, which come from the structure of the code.
No explicit fast, parallel construction is given for the $[[510,16,24]]$ code.
We assume that such a construction exists for the code block, but not for the surface-code ancilla patches of the magic engine, which have a different code structure, farther away from the one covered by~\citep{BerentCohenQuintavalle2026Lifted}.
Fast surgery reduces the number of rounds per measurement, but not the reaction time.
The reaction steps of the baseline circuits add up to only $\sim6.5$ days, but they make up about a third of the runtime of row 7.
We therefore apply this lever only to the part of the runtime made of syndrome-extraction rounds.
\end{itemize}

In our model, the demand is the total number of $\ket{T}$ states divided by the runtime, so it grows from $1.3~\mathrm{s}^{-1}$ at baseline to $\sim14~\mathrm{s}^{-1}$ in row 5.
The engine also speeds up, because its logical cycle shrinks together with the time of one
round.
With rounds of $1.8$~ms, one engine supplies $\sim24~\mathrm{s}^{-1}$, i.e.\ about
$1.8$ times the demand of row 5.
The parallel and fast-surgery scenarios increase the average $\ket{T}$-state demand from
approximately $1.3~\mathrm{s}^{-1}$ to $130~\mathrm{s}^{-1}$ and $1400~\mathrm{s}^{-1}$,
respectively.

With the $4155$-qubit engine of~\citep{Iceberg26}, a cycle of about $23$ rounds of $1.8$~ms
and a reject rate of about $2\%$, one engine supplies about $24$ accepted states per second.
Row 6 therefore needs six engines, i.e.\ five more than the baseline.
We suppose that these engines are shared by the processors, while~\citep{Iceberg26} associates one engine with each processing unit.
The layout of~\cref{fig:cumulative}(d) does not show the routing of the $\ket{\CCZ}$ states between engines and processors.
Assuming that each of the nine additional processors (we suppose we parallelize blocks ten by ten) requires $765$ qubits for its code block and $975$ qubits for gadgets and bridges, the five additional engines, the processors and the cellulation overhead add approximately $38{,}400$ qubits.
This corresponds to approximately $61\%$ of the baseline footprint.

For row 7, we do not assume that fast surgery applies to the engine because its cycle comes
from repeated measurements on surface-code ancilla patches.
Lifted surgery on the other hand concerns abelian group-algebra codes such as the GB code.
The engine cycle therefore stays at about $23$ rounds.
With the reaction steps kept, row 7 lasts about $18$ days, and about $58$ engines are
required, i.e.\ $57$ more than the baseline, which adds approximately $236{,}800$ qubits.
We estimate the lifted-surgery footprint by scaling from the explicit example in
\citep{BerentCohenQuintavalle2026Lifted} where a $180$-qubit code block becomes a
$315$-qubit processing block, an increase of $75\%$ relative to the original block. Applying
this ratio to our $765$-qubit GB code block gives approximately $575$ additional qubits per
processor.
If each of the ten processors requires one lifted-surgery auxiliary system, this adds
approximately $5{,}750$ qubits.
With the processors and cellulation overhead above, the cumulative increase is therefore
approximately $260{,}000$ qubits, i.e.\ approximately $410\%$ of the baseline footprint, or
about $323{,}000$ physical qubits in total.
Row 7 is thus dominated by the magic engines (\cref{fig:cumulative}(d)).

Note that the footprint does not include the space of the $8T$-to-$\CCZ$ circuits, which we would not have time to do in-place as in the baseline \cref{par:magic}.
Charging one $765$-qubit block per engine would add about $4{,}600$ qubits in row 6 ($6$ engines, $\simeq7\%$ of the baseline) and about $44{,}000$ in row 7 ($58$ engines, $\simeq14\%$ of the total), which does not
change the conclusion that the engines dominate the footprint.

\Cref{fig:cumulative}(c) shows the physical space-time volume, i.e.\ the number of physical qubits times the runtime, of each step.
The logical volume of the algorithm, $Q\times N$ with $Q=1200$ logical qubits and $N=9\times10^7$
Toffoli gates, does not change.
Every lever actually decreases the physical volume, for a total factor $\sim210$.
Magic engines become the bottleneck when the runtime decreases significantly.
In row 7, the engines make up $\sim75\%$ of the volume, so further gains would have to come
from cheaper $\ket{T}$ states rather than from faster execution.

\section{Mitten architecture showcase}
\label{app:mitten}

This appendix describes the adaptation of the pipeline to the $[[200,40,12]]$ Mitten code~\citep{Bhardwaj26mitten}.
We report architecture-level timing extrapolations for this instance under
the compilation and hardware assumptions described below.
Under the logical-error model considered here, this instance does not meet the reliability requirement for the full ECC-256 computation.

\subsection{Code choice and reliability}

For Mitten codes, the $[[200,40,12]]$ instance has a reported logical error rate of approximately $10^{-9}$ per syndrome-extraction round at $p=10^{-3}$~\citep{Bhardwaj26mitten}.
We use 12 extraction rounds per logical cycle, of order the code distance~\citep{Bhardwaj26mitten}.

This pipeline yields a total runtime of approximately $6.71\times10^8$~s.
Counting the extraction rounds of the compiled schedule directly, and scaling the measured building blocks to the full computation, the modeled computation contains
\begin{equation}
N_{\mathrm{round}}
\simeq4.09\times10^{10}
\end{equation}
sequential extraction rounds.
With $Q=1200$ logical qubits, the full ECC computation contains
\begin{equation}
N_{\mathrm{loc}}^{\mathrm{round}}
=QN_{\mathrm{round}}
\simeq4.91\times10^{13}
\end{equation}
logical-qubit--round locations.
Under the same independent-round, effective-noise approximation, this gives an expected number of logical failures of about $4.91\times10^4$.

Under this independent-round, effective-noise model, the
$[[200,40,12]]$ Mitten instance does not meet the reliability
requirement for the full ECC-256 computation.
Its timing estimate nevertheless illustrates how the pipeline handles a code with a different block size and logical interface.
The estimate is conditional on the compilation and hardware assumptions described below and is not a fault-tolerant runtime estimate for ECC-256.

We do not report a physical-qubit footprint for a reliable Mitten-based implementation.
Such an estimate would require a code instance meeting the workload's reliability requirement.

\subsection{Circuit-unit size}

The Mitten processor contains $K_{\mathrm{Mitten}}=40$ logical slots.
With the same processor-qubit counting rules as for GB, the architectural maximums are $n=13$ for ordinary adders and $n=9$ for controlled adders.

A batch of $n$ positions compiles $n$ adder positions in one circuit unit.
For Mitten we also tried batches with $n>1$.
However, the number of Clifford-frame branches grows too fast with $n$.
Explicit propagation of these branches makes the batched Mitten circuits too expensive for the current compiler.
The reported Mitten experiments therefore use $n_{\mathrm{compile}}=1$ for both adders and controlled adders.
This means that each unit handles a single position and uses only a small part of the $40$ slots.
We then scale this unit to the full ECC computation.
The Mitten timings are therefore not optimized for the processor size.
The Mitten lookup is modeled as for GB, with $K_{\mathrm{Mitten}}-3=37$ word qubits per chunk, hence $7$ chunks, and measured values $t_{\mathrm{leaf}}=0.69$~s, $t_{\mathrm{upper}}=4.67$~s, $t_{\mathrm{tel}}=3.94$~s and $\delta t_{\mathrm{tel}}=0.55$~s, giving $1.23\times10^6$~s per lookup.
Improving the representation and propagation of Clifford-frame branching to make the batch version of Mitten tractable is a natural direction for future versions of the tool.

\subsection{Space and time results}

\begin{table}[ht]
\centering
\scriptsize
\setlength{\tabcolsep}{4pt}
\renewcommand{\arraystretch}{1.18}
\begin{tabular}{lc}
\toprule
& \textbf{Mitten} \\
\midrule
Logical block & $[[200,40,12]]$ \\
Rounds per logical cycle & 12 \\
Adder compile batch & 1 \\
Controlled-adder batch & 1 \\
Lookup batch & 37 word qubits \\
Adder contribution & ${2.43\times10^{14}}\,\unit{\micro\second}$ \\
Controlled adder & ${2.59\times10^{14}}\,\unit{\micro\second}$ \\
Lookup & ${1.69\times10^{14}}\,\unit{\micro\second}$ \\
Runtime & $\mathbf{21.25\,\mathrm{yr}}$ \\
\bottomrule
\end{tabular}
\caption{ECC-256 timing results for the Mitten showcase, for
$9.0\times10^7$ Toffolis and $1200$ logical qubits.
The value is an architecture-level extrapolation for the
available distance-12 instance.}
\label{tab:ecc-results-mitten}
\end{table}

For the particular implementations and assumptions studied, the Mitten timing extrapolation is smaller than the GB estimate:
$t_{\mathrm{Mitten}}/t_{\mathrm{GB}}
=21.25/51.84\simeq0.410$.
This ratio compares the modeled implementations, not two code
instances satisfying the same full-computation reliability requirement.
In particular, the Mitten estimate uses single-position adder and controlled-adder units, as described above.

\subsection{Magic-state demand}

With the same assumptions as in~\cref{par:magic}, the workload-averaged demands, with
$N_{\CCZ}=1.44\times10^8$ after the $7$-fold repetition of the lookup Toffolis, are
\begin{equation}
R_{\CCZ}^{\mathrm{Mitten}}
=0.215~\mathrm{s}^{-1},
\qquad
R_T^{\mathrm{Mitten}}
\simeq1.72~\mathrm{s}^{-1}.
\end{equation}
This corresponds to one \CCZ{} approximately every $4.66$~s.
With an engine cycle of about $23$ rounds,
$t_{\mathrm{eng}}=23\times16.4~\mathrm{ms}\simeq0.38$~s, and a reject rate of about $2\%$,
a single magic engine has an accepted production rate of $\simeq2.6~\mathrm{s}^{-1}$, above
the average consumption rate of $1.72~\mathrm{s}^{-1}$.

We assume that the engine parameters of~\cref{par:magic} ($p_{\mathrm{out}}=10^{-9}$,
$d_a=7$) hold at the physical error rate of the Mitten code, which we have not verified.
As for GB, this comparison does not establish that instantaneous demand can be met without a detailed factory schedule.

\end{document}